\pdfoutput=1
\documentclass[acmsmall,screen]{acmart}
\setcopyright{none}
\renewcommand\footnotetextcopyrightpermission[1]{}
\setcopyright{rightsretained}
\acmYear{2027}
\acmJournal{PACMPL}
\acmVolume{11}
\acmNumber{OOPSLA}
\received{2026-10-14}
\received[accepted]{2026-12-19}

\usepackage{booktabs}   %
\usepackage{subcaption} %

\usepackage{listings}
\usepackage{multirow}
\usepackage{graphicx}
\usepackage{url}
\usepackage{hyperref}
\usepackage{xspace}
\usepackage[inline,shortlabels]{enumitem}
\usepackage[T1]{fontenc}
\usepackage[scaled=0.75]{beramono}
\usepackage[inference]{semantic}
\usepackage{algorithmicx}
\usepackage[noend]{algpseudocode}
\usepackage{tabularx,array}
\usepackage{amsmath}
\usepackage{thmtools}
\usepackage{stackengine}
\usepackage{wrapfig}
\usepackage{tikz}
\usetikzlibrary{decorations.pathmorphing}
\usepackage{comment}
\usepackage{fluxlistings}
\usepackage{cleveref}
\usepackage{caption}

\hypersetup{colorlinks,
  linkcolor=ACMDarkBlue,
  citecolor=ACMPurple,
  urlcolor=ACMDarkBlue,
  filecolor=ACMDarkBlue}

\newcommand{\emphbf}[1]{\textbf{\emph{#1}}}

\newif\ifdraft
\drafttrue

\ifdraft
\newcommand{\todo}[1]{}

\newcommand{\ck}[1]{{\textcolor{ACMDarkBlue}{(Cole: {#1})}}}
\newcommand{\nl}[1]{\textcolor{ACMPurple}{(Nico: {#1})}}

\newcommand{\cktodo}[1]{{\textcolor{ACMDarkBlue}{(Cole TODO: {#1})}}}

\else

\newcommand{\todo}[1]{}
\newcommand{\ck}[1]{}
\newcommand{\nl}[1]{}
\newcommand{\cktodo}[1]{}
\newcommand{\ruyi}[1]{}
\newcommand{\ruyirm}[1]{}
\newcommand{\np}[1]{}
\fi

\makeatletter
\renewcommand\paragraph{\@startsection{paragraph}{4}{0pt}%
  {-.2\baselineskip \@plus -2\p@ \@minus -.2\p@}%
  {-3.5\p@}%
  {\ACM@NRadjust{\bfseries\itshape\@adddotafter}}}
\makeatother

\makeatletter %
\def\arcr{\@arraycr}
\makeatother

\newcommand{\etc}{\emph{etc}\xspace}
\newcommand{\ie}{\emph{i.e.}\xspace}

\newcommand{\eg}{\emph{e.g.}\xspace}

\newcommand{\tname}[1]{\textsc{#1}\xspace}
\newcommand{\tool}{\tname{Wick}}
\newcommand{\lh}{\tname{liquidhaskell}}
\newcommand{\tflux}{\tname{Flux}}
\newcommand{\verus}{\tname{Verus}}
\newcommand{\tdafny}{\tname{Dafny}}
\newcommand{\tfstar}{\tname{F$^{*}$}}
\newcommand{\tprusti}{\tname{Prusti}}
\newcommand{\zthree}{\tname{Z3}}
\newcommand{\hornspec}{\tname{HornSpec}}

\newcommand{\wkvar}{\omega}
\newcommand{\kvar}{\kappa}

\newcommand{\yargs}{\overline{y}}

\newcommand{\constr}{c}
\newcommand{\sol}{\sigma}
\newcommand{\ksol}{\sol_\kvar}
\newcommand{\wsol}{\sol_\wkvar}
\newcommand{\fa}[3]{\forall~#1~{:}~#2.\ #3}

\newcommand{\rowlen}{\ensuremath{{\mathit{row}}}}
\newcommand{\olen}{\ensuremath{\len{o}}\xspace}
\newcommand{\ilen}{\ensuremath{\len{i}}\xspace}
\newcommand{\wlen}{\ensuremath{\len{w}}\xspace}
\newcommand{\rlen}{\ensuremath{\len{r}}\xspace}
\newcommand{\xlen}{\ensuremath{\len{x}}\xspace}
\newcommand{\ylen}{\ensuremath{\len{y}}\xspace}
\newcommand{\zlen}{\ensuremath{\len{z}}\xspace}
\newcommand{\mlen}{\ensuremath{\len{m}}\xspace}

\newcommand{\vlen}{\ensuremath{\len{v}}\xspace}
\newcommand{\rstart}{\ensuremath{r_{\text{start}}}\xspace}
\newcommand{\rend}{\ensuremath{r_{\text{end}}}\xspace}

\newcommand{\inputslen}{\ensuremath{\len{\text{inputs}}}\xspace}
\newcommand{\imax}{\ensuremath{i_{\text{max}}}\xspace}
\newcommand{\jmax}{\ensuremath{j_{\text{max}}}\xspace}
\newcommand{\len}[1]{#1_{\text{len}}}

\newcommand{\HintTy}{\ensuremath{\mathit{Hint}}}

\newcommand{\sInt}{\mathsf{int}}

\definecolor{commentgreen}{rgb}{0.25,0.5,0.35}
\definecolor{darkred}{rgb}{0.7,0,0}
\definecolor{darkblue}{rgb}{0,0,0.5}

\algrenewcommand\algorithmicrequire{\textbf{Input:}}
\algrenewcommand\algorithmicensure{\textbf{Output:}}
\algnewcommand{\LineFor}[2]{
  \State\algorithmicfor\ {#1}\ \algorithmicdo\ {#2}}
\algnewcommand\algorithmicswitch{\textbf{match}}
\algnewcommand\algorithmiccase{\textbf{case}}
\algnewcommand\algorithmiccontinue{\textbf{continue}}
\algdef{SE}[SWITCH]{Switch}{EndSwitch}[1]{\algorithmicswitch\ #1}{\algorithmicend\ \algorithmicswitch}%
\algdef{SE}[CASE]{Case}{EndCase}[1]{\algorithmiccase\ #1:}{\algorithmicend\ \algorithmiccase}%
\algtext*{EndSwitch}%
\algtext*{EndCase}%

\newcommand{\many}[1]{\overline{#1}}

\newcommand{\codeinline}[1]{\lstinline[basicstyle=\ttfamily]{#1}}

\newcommand{\dotprod}{\inlineflux{dot\_product}\xspace}
\newcommand{\matmul}{\inlineflux{matmul}\xspace}

\newcommand{\neural}{\inlineflux{Neural}\xspace}
\newcommand{\wave}{\inlineflux{WaVe}\xspace}
\newcommand{\vecdeque}{\inlineflux{VecDeque}\xspace}
\newcommand{\pldibench}{Simple Vector Bounds\xspace}

\newcommand{\procname}[1]{\ensuremath{\mathsf{#1}}}
\newcommand{\kwDef}{\mathbf{def}}
\newcommand{\kwWhere}{\mathbf{where}}
\newcommand{\FocusP}{\procname{ConcretizePred}}
\newcommand{\Hint}{\procname{SolveExt}}
\newcommand{\Hints}{\procname{RefineSynth}}
\newcommand{\Fixpoint}{\procname{SolveInt}\xspace}
\newcommand{\MkHint}{\procname{MkHint}}
\newcommand{\TheHint}{\procname{Hint}}
\newcommand{\WkVars}{\procname{ExtVars}}
\newcommand{\QuantElim}{\procname{QuantElim}\xspace}
\newcommand{\Focus}{\procname{Concretize}\xspace}
\newcommand{\Cubes}{\procname{Cubes}\xspace}
\newcommand{\SmtValid}{\procname{SmtValid}\xspace}
\newcommand{\PruneVacuous}{\procname{PruneVacuous}\xspace}
\newcommand{\extl}[1]{\ensuremath{{#1}^{\circ}}}
\newcommand{\conj}[1]{\ensuremath{{#1}^{*}}}
\newcommand{\kwCaseOf}[1]{\mathbf{{case}}\ {#1}\ \mathbf{of}}
\newcommand{\ttrue}{\mathit{True}}
\newcommand{\tfalse}{\mathit{False}}

\newcommand{\wsoltrivial}{\sol_\wkvar^{\top}}

\newcommand{\constrs}{\many{c}}
\newcommand{\kconstrs}{\many{c}_\kvar}
\newcommand{\rconstrs}{\many{c}_r}

\newcommand{\reftty}{\mathit{Reft}}
\newcommand{\cstrty}{\mathit{Cstr}}
\newcommand{\extcstrty}{\extl{\mathit{Cstr}}}
\newcommand{\conjcstrty}{\conj{\mathit{Cstr}}}
\newcommand{\predty}{Pred}
\newcommand{\extlpredty}{\extl{\mathit{Pred}}}

\newcommand{\extvarty}{\mathit{ExtVar}}
\newcommand{\intvarty}{\mathit{IntVar}}
\newcommand{\varty}{\mathit{Var}}

\Crefformat{section}{{}#2\S#1#3}
\crefformat{section}{{}#2\S#1#3}
\Crefformat{subsection}{{}#2\S#1#3}
\crefformat{subsection}{{}#2\S#1#3}
\Crefformat{subsubsection}{{}#2\S#1#3}
\crefformat{subsubsection}{{}#2\S#1#3}
\Crefformat{figure}{{}#2Fig. #1#3}
\crefformat{figure}{{}#2Fig. #1#3}
\Crefformat{line}{{}#2line #1#3}
\crefformat{line}{{}#2line #1#3}
\Crefformat{table}{{}#2Table #1#3}
\crefformat{table}{{}#2Table #1#3}

\newcommand{\synthpct}{84\%}

\newcommand{\redsquiggly}[1]{%
  \tikz[baseline=(X.base)]{
    \node[inner sep=0pt, outer sep=0pt] (X) {\ensuremath{#1}};
    \draw[red, decorate, decoration={snake, amplitude=0.5pt, segment length=3pt}]
      ([yshift=-1.5pt]X.south west) -- ([yshift=-1.5pt]X.south east);
  }%
}

\begin{document}

\title{Polarized Contract Synthesis}

\author{Cole Kurashige}
\affiliation{%
  \institution{University of California, San Diego}
  \country{USA}
}
\email{ckurashige@ucsd.edu}

\author{Nico Lehmann}
\affiliation{%
  \institution{University of Chile}
  \country{Chile}
}
\email{nlehmann@dcc.uchile.cl}

\author{Ranjit Jhala}
\affiliation{%
  \institution{University of California, San Diego}
  \country{USA}
}
\email{rjhala@ucsd.edu}

\renewcommand{\shortauthors}{C. Kurashige, N. Lehmann, and R. Jhala}

\begin{abstract}
Modular contract annotations --- preconditions, postconditions, and loop
invariants --- are a prerequisite for scalable program verification, but
writing them by hand is tedious and error-prone.
Prior automated approaches, based on logical abduction, SyGuS, or data-driven
sampling, are limited to integer-manipulating programs and cannot handle
collections, closures, or generics, because they rely on quantifier
elimination over the full verification condition.
We introduce \tool, a method that overcomes these limitations using
two insights.
First, we use \emph{refinement typing} to decompose reasoning about
collections, closures, and polymorphism into simple quantifier-free
Horn constraints, allowing an off-the-shelf \emph{quantifier elimination} (QE)
procedure to solve for unknown contract refinements directly.
Second, we introduce \emph{polarization} to solve the generated Horn constraints
in a fashion where the internal variables (corresponding to loop invariants)
are first minimized, in order to then let us find maximized solutions for the
external variables (corresponding to contracts) via QE.
We implement \tool as an interactive extension to the \tflux refinement
type checker for Rust, which whenever verification fails, suggests
a contract that resolves the failure.
We evaluate \tool on four Rust crates totaling approximately 9\,KLOC,
covering a range of features and verification goals from vector bounds
checking to sandbox isolation.
\tool automatically synthesizes \synthpct\ of the required refinements in under
10 seconds, reducing the number of contracts the programmer must supply by
nearly an order of magnitude.
Finally, we show that relative to \hornspec,
the state-of-the-art symbolic contract synthesis tool,
\tool synthesizes 60\% more contracts an order faster.
Further, we demonstrate that \tool lets
frontier Language Models of varying sizes
verify a 7\,KLOC code base more reliably,
while taking 13-30\% less time and 50-70\% less cost.

\end{abstract}


\maketitle

\section{Introduction} \label{sec:intro}

Writing formal specifications can be a bit of a chore.
Not top-level specifications, mind you, which
define the \emph{verification goal}, \ie what
we ultimately want to prove about our code.
No, the tedious ones are the contract annotations ---
the preconditions, postconditions, and loop invariants ---
that the programmer must write for \emph{every} function
to permit \emph{modular}, and hence,
scalable verification.

\paragraph{The Problem}
For example, consider the Rust code
in \autoref{fig:mini-neural-verus}
which implements a \inlineflux{dot_product}
computation over two vectors, and then builds
upon it to create a small neural network forward propagation library.
Suppose that our \emph{goal} is just to
\emph{statically verify} that code does
not perform any out-of-bounds vector accesses,
of which there are just two:
\inlineflux{x[i]} and \inlineflux{y[i]}.
To scale to large code bases, all automatic
program-logic based verifiers like
\tdafny~\cite{dafny}, \tfstar~\cite{fstar},
\verus~\cite{verus} or \tprusti~\cite{prusti2022}
require that the programmer provide
\emph{contract annotations} that make
it possible to verify each function
in isolation.
The shaded lines in \autoref{fig:mini-neural-verus}
highlight the modular annotations
required to persuade \verus~
--- \tdafny, \etc. would require similar annotations ---
that the Rust code is indeed
safe with respect to vector bounds.
As you can see, these annotations can be quite
\emph{substantial} which makes it rather tiresome
to have to spell them out.
Worse, in the presence of generic collections
or closures, the contracts can be quite
\emph{complicated}, requiring universal
quantifiers to specify invariants of nested
collections or pre- or postconditions for the
closures, which ends up steepening the learning
curve for such tools, even to verify relatively
simple properties like bounds safety!

\paragraph{Prior Approaches}
There have been several different attempts
to address the problem of writing
such modular contracts.
First, prior work has approached the problem
of synthesizing preconditions as one of
\emph{logical abduction}: finding the
assumptions on the input values needed to prove
some assertion or goal in the body of the function
\cite{dilligPLDI12}, roughly by performing
\emph{quantifier elimination} on the verification
condition, to remove the local variables and
leave behind a constraint only on the input parameters.
Others have looked at \emph{data-driven} approaches
based on sampling (and then partitioning) the space
of input parameters depending on whether they meet
or violate the verification goal \cite{millstein2016}.
Finally, since finding the precondition is intertwined
with finding appropriate loop invariants, recent work
has looked at generalizing the problem to one of finding \emph{optimal}
solutions for Horn Constraints, using a combination of quantifier elimination
and Syntax-Guided Synthesis (enumerating candidate contracts
from a grammar) \cite{hornspec, optimal-chc}.
Owing to the difficulty of reasoning about
universally quantified assertions, all of this
prior work is limited to integer manipulating
programs, and cannot handle collections, closures,
and generics, like those in
\autoref{fig:mini-neural-verus}.

\paragraph{\tool}
We introduce \tool, a method to automatically
synthesize modular contracts in a goal-directed
fashion.
\tool is based on the key insight that we can overcome
the limitations of the quantifier elimination approach
using \emph{refinement types} and then disentangling the
synthesis of contracts and invariants via \emph{polarization}.
We develop these ideas via the following contributions.

\paragraph{1. Refinement and Elimination}
Our first contribution is to show how
refinement typing and quantifier elimination
can be combined in a goal-directed fashion,
to synthesize contracts as follows.
First, we represent the unknown
modular contract for each function
with a \emph{template}, which is
the function's type with Horn
variables representing the
contract's as-yet-not-known
refinements.
These templates reduce the
problems of synthesizing the
different kinds of contracts, \ie
preconditions and postconditions,
into a unified problem of solving
for the unknown variables.
Second, we use \emph{refinement typing}
to generate a Horn verification condition (CHCs)
for each function, whose satisfiability
implies that the function is safe.
Crucially, refinement typing decomposes
reasoning about collections, closures, and
polymorphism into simple, quantifier-free
Horn constraints, effectively exploiting
syntactic typing discipline to eschew
the difficult problem of reasoning
about --- let alone synthesizing ---
universally quantified assertions.
Thus, thanks to the decomposition, we use
an off-the-shelf quantifier elimination (QE)
procedure, implemented in \tname{Z3} \cite{z3},
to find appropriate solutions for the Horn
variables, which then yield the desired
modular contracts.

\paragraph{2. Polarization}
Refinement typing and quantifier elimination
synthesize over half the contracts in our benchmarks,
but get stymied once contract synthesis becomes
entangled with invariant synthesis: to get desirable
\emph{general} contracts, we require \emph{specific}
invariants.
Our second contribution is to disentangle this
coupled synthesis problem via \emph{polarization},
where we observe that in the CHCs generated for
each function, the Horn variables play two distinct roles:
\emph{internal} variables, that represent unknown
loop invariants, control flow joins, or polymorphic
refinement instances, and
\emph{external} variables, that represent the actual
contracts that we wish to synthesize.
We show that to synthesize general contracts, we need to find
\emph{maximal} solutions for the external variables, which requires
the \emph{minimal} possible solution for the internal variables.
We cut the knot by using an existing engine to \emph{first}
compute a minimal solution for the internal variables.
We apply this solution, leaving as a residue the external
variables which we then maximize by quantifier elimination.

\paragraph{3. Evaluation}
Our third contribution is an implementation of our method
in \tool, which works by \emph{interactively} offering
suggestions that fix verification failures reported by
the \tflux refinement type checker for Rust.
We present an evaluation of \tool on a set of four
Rust crates that test different code features and
verification goals, ranging from vector bounds checking
to enforcing isolation in a WebAssembly sandbox runtime.
We show that over our benchmarks, totaling about 9\,KLOC,
\tool is able to automatically synthesize \synthpct\ of the
refinements needed for verification in under 10s,
making it both efficient enough for interactive use,
and precise enough to reduce programmer effort by
nearly an order of magnitude.
We compare \tool to two state-of-the-art approaches.
We evaluate \hornspec, the state-of-the-art in symbolic synthesis,
on the same benchmarks, and show
\tool is an order of magnitude faster, and yet solves
60\% more constraints.
Among \hornspec's solutions, only 10\% are unsolved by \tool.
We evaluate frontier Language Models of varying parameter size with
and without \tool on our largest code base --- \wave (7\,KLOC) ---
and show that with \tool, the models are more reliable,
while taking 13-30\% less time and 50-70\% less cost.

\section{Overview}\label{sec:overview}

Let's commence with an overview that motivates the problem
of \emph{modular contract synthesis} and then illustrates
how refinement typing and quantifier elimination can be used
to solve it.

\begin{figure}[t!]
\centering
\includegraphics[width=0.98\textwidth]{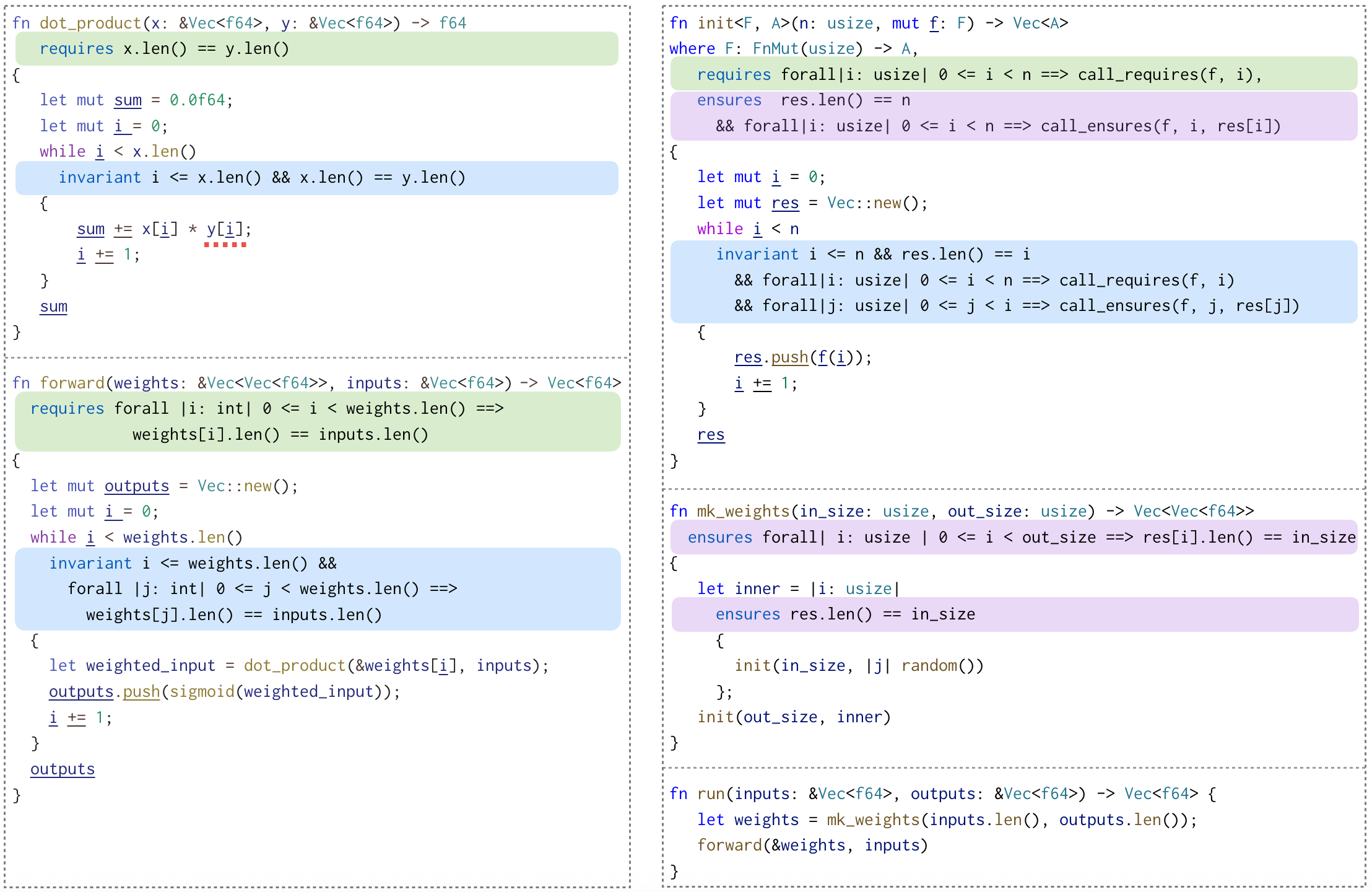}
\caption{The MiniNeural worked example, \verus contracts highlighted.
  Preconditions are green, postconditions purple,
  and loop invariants blue. All of these contracts prove safety
  of a single underlined vector access \codeinline{y[i]}.
}
\label{fig:mini-neural-verus}
\end{figure}

\paragraph{Forward Propagation in a Neural Layer}
As a running example, consider the code in
\autoref{fig:mini-neural-verus} that implements
the forward propagation step of a simplified neural
network layer, using five functions.
For the moment, ignore the highlighted code blocks:
we will return to them presently.
\begin{itemize}
\item \codeinline{dot_product} takes two vectors
      and loops over them to compute their dot product
\item \codeinline{forward} multiplies a matrix of
      \codeinline{weights} with a vector of \codeinline{inputs}
      by iteratively invoking \codeinline{dot_product} on
      each row of the matrix and the input vector
\item \codeinline{init} uses a closure to initialize
      a vector of a given size \codeinline{n}.
\item \codeinline{mk_weights} uses \codeinline{init} to
      build the weight matrix for a network layer
\item \codeinline{run} connects the pieces by making
      a weight matrix and running \codeinline{forward}
      on it.
\end{itemize}

\paragraph{Goal: Static Bounds Verification.}
Our goal is to \emph{statically verify} that the code
in \autoref{fig:mini-neural-verus} does not access
any vector out of bounds.
There are exactly two vector accesses,
\codeinline{x[i]} and \codeinline{y[i]} within \codeinline{dot_product}.
Hence, we want to ensure that for both
vectors \codeinline{x} and \codeinline{y},
the index \codeinline{i} is in bounds.

\begin{figure}[t!]
\centering
\includegraphics[width=0.98\textwidth]{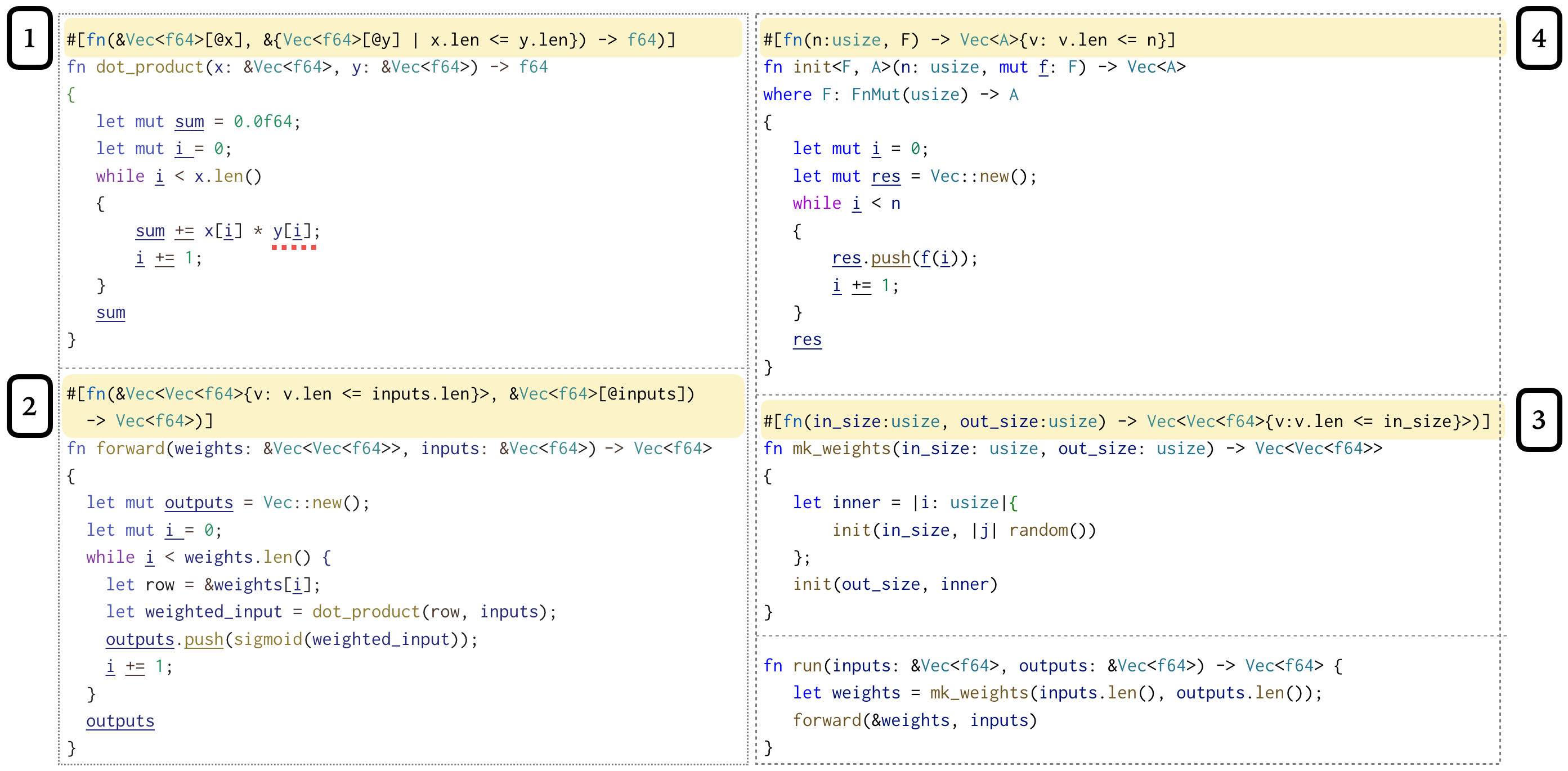}
\caption{MiniNeural with \tflux contracts synthesized by \tool (yellow)
  which verify \codeinline{y[i]} is in bounds.
}
\label{fig:mini-neural-flux}
\end{figure}

\subsection{Problem: Verification Requires Modular Contract Annotations}\label{sec:verus-contracts}
For scalability, automatic verifiers
like \tdafny, \tfstar, \verus, or \tflux are \emph{modular}
in that they verify each function in isolation.
To do so, they require that each function
in the program be annotated with a \emph{contract}
that specifies the \emph{preconditions} that
the function \codeinline{requires} every caller to establish
upon entry, and the \emph{postconditions}
the function \codeinline{ensures}
upon return.
Further, loops must be annotated with an \emph{inductive invariant}: an
assertion that is checked to hold at \emph{each}
iteration, thereby allowing the verifier to verify postconditions
of an unbounded number of iterations.

\paragraph{Writing Contracts is Hard.}
Sadly, these annotations are often quite substantial
and complicated, and it can be difficult and tiresome
to have to spell them out to a verifier such as \verus~\citep{verus}.
For example, the green, purple, and blue highlighted blocks
in \autoref{fig:mini-neural-verus} respectively show
the preconditions, postconditions, and inductive invariants that
are required to convince \verus that the accesses
\codeinline{x[i]} and \codeinline{y[i]} in \codeinline{dot_product}
are always within the bounds of their respective vectors.

\begin{itemize}
\item{\textbf{Preconditions:}} Let us begin in \codeinline{dot_product}.
  The access \codeinline{x[i]} is safe because the loop guard guarantees
  \codeinline{i} is within bounds (\codeinline{i < x.len()}).
  However, the access \codeinline{y[i]} is only safe when \codeinline{y}
  is at least as long as \codeinline{x}.
  This precondition is explicitly annotated in the \codeinline{requires} clause.

\item{\textbf{Quantifiers:}} The code in \codeinline{forward} iterates
  over the rows of the \codeinline{weights} matrix. Thus, the precondition
  for \codeinline{dot_product} holds at each iteration only if \emph{all}
  the rows of the matrix satisfy the precondition, \ie have the
  same length as the \codeinline{inputs} vector. This must therefore be
  manually specified in the \emph{universally quantified} \codeinline{requires}
  clause of \codeinline{forward}.

\item{\textbf{Postconditions:}} Next, \codeinline{mk_weights} builds the
  weight matrix that is passed into \codeinline{forward} in \codeinline{run}.
  To establish its precondition at this call-site,
  we must write a (universally quantified)
  \codeinline{ensures} clause on \codeinline{mk_weights} that
  specifies its output matrix matches \codeinline{forward}'s dimensions.

\item{\textbf{Closures:}} Finally, \codeinline{mk_weights} uses the
  generic \codeinline{init} function to build the weight matrix,
  using an \emph{inner} call to fill the elements of a single
  row, and an \emph{outer} call to fill the matrix with these rows.
  Thus, to check the postcondition of \codeinline{mk_weights},
  we must further provide a complex, universally quantified
  contract that describes the precondition and postcondition
  of the \emph{generic closure} \codeinline{f} which \codeinline{init} uses
  to initialize the individual vector cells.

\item{\textbf{Inductive Invariants:}} Finally, the problem is exacerbated
  by loops that require complex universally quantified inductive invariants
  as shown in \codeinline{forward}
  and \codeinline{init}.
\end{itemize}

In short, a lot of work, just to verify that two
vector accesses are not out-of-bounds!
Recent work on automatically inferring modular
contracts~\citep{hornspec} can handle control flow
like the loop in \inlineflux{dot_product}, but it
is limited to quantifier-free linear arithmetic
preconditions and invariants,
and hence is insufficient
for programs like our example
that use generics, collections, and closures.

\subsection{Contract Synthesis with \tool}
We introduce \tool, which extends \tflux
to automatically synthesize modular contracts to simplify formal
verification.
\tool works by \emph{interactively} offering suggestions
that fix unprovable conditions reported by the \tflux verifier.
We illustrate \tool using the code in \autoref{fig:mini-neural-flux},
the same as \autoref{fig:mini-neural-verus} without contracts.
For now, ignore the yellow blocks which are \tool's synthesized contracts.

\paragraph{Iteration 1: Preconditions}
The programmer starts by running \tool on the Rust code without any
extra annotations.
At this point, \tool reports the following error inside
\codeinline{dot_product}
\begin{fluxsh}
@@ error[E0999]: refinement type error@@
 31 |         sum += x[i] * y[i];
    |                        @!^^^ a precondition cannot be proved!@
@@ help: try adding the refinement@@
 28 | #[fn(&Vec<f64>[@`$\xlen$`], &{Vec<f64>[@`$\ylen$`] | `$\xlen \le \ylen$`}) -> f64]
\end{fluxsh}
The error consists of two parts.
The first part says the \tflux verifier cannot prove the access
\codeinline{y[i]} is within bounds --- for space, we elide
a message explaining the precondition is for \codeinline{Vec} indexing.
The second part contains the suggestion to add the following
\emph{refined signature} to \codeinline{dot_product}
\begin{fluxsh}
#[fn(&Vec<f64>[@`$\xlen$`], &{Vec<f64>[@`$\ylen$`] | `$\xlen \le \ylen$`}) -> f64]
\end{fluxsh}
Here \codeinline{@}$\xlen$ and \codeinline{@}$\ylen$
bind the respective input vector lengths as \emph{refinement variables},
and the \emph{refinement type} on the second
argument uses those variables to give the precondition
$\xlen \le \ylen$~\citep{flux}.

In our IDE integration, the developer can simply \emph{accept}
the suggestion (from the ``Quick Fix'' menu) after which the refined
signature for \codeinline{dot_product} (highlighted in yellow and marked
\textbf{1} in \Cref{fig:mini-neural-flux}) gets inserted
into the source code.
Note that this refinement type has a \emph{weaker}
precondition than the one in \verus: it suffices
for the length of \codeinline{y} to be at least
as large as (but not necessarily equal to) the
length of \codeinline{x} (but of course, the developer
may edit it if they wish to make it stronger).
Unlike \verus, which requires an invariant annotation
on the loop, \tool can synthesize the specification
and then verify \codeinline{dot_product} against that
specification by then \emph{also} synthesizing the loop
invariant.

\paragraph{Iteration 2: Quantified Preconditions}
Upon re-running the verifier after accepting the
above contract, the programmer is presented with
a new verification error at the call to \codeinline{dot\_product}
inside \codeinline{forward}.
Now, \tool suggests \codeinline{forward} be given the
contract (marked \textbf{2} in \autoref{fig:mini-neural-flux})
\begin{fluxsh}
fn(&Vec<Vec<f64>{`$\vlen$`: `$\vlen \le \inputslen$` }>, &Vec<f64>[@`$\inputslen$`]) -> Vec<f64>
\end{fluxsh}
This contract uses the \emph{compositionality of types}
to specify, via an \emph{input type}, the precondition
that \emph{all rows} (\ie the inner vectors) of the
\codeinline{weights} matrix must have length at least
as large as the length of the \codeinline{inputs} vector.
As before, \tool can synthesize the specification
without further guidance, whereas \verus requires a
quantified inductive invariant as we saw in
\cref{sec:verus-contracts}.

\paragraph{Iteration 3: Quantified Postconditions}
Next, after accepting the above contract, the programmer
is swiftly presented with a verification error at the call
to \codeinline{forward} inside \codeinline{run}.
This time, \tool suggests that \codeinline{mk_weights} be given the
following refinement type (marked \textbf{3} in
\autoref{fig:mini-neural-flux})
\begin{fluxsh}
fn(in_size: usize, out_size: usize) -> Vec<Vec<f64>{`$\vlen$` : `$\vlen \le$` in_size}>
\end{fluxsh}
where the \emph{output type} specifies the
postcondition that \emph{all rows} of the
matrix returned by \codeinline{mk_weights}
must have length at most the
length of the \codeinline{inputs} vector
passed to \codeinline{run}, so that the call
to \codeinline{forward} can be verified.
Unlike the first two iterations, this hint is on a \emph{postcondition}.

\paragraph{Iteration 4}
Finally, with these contracts,
\tool suggests the following for \codeinline{init}
(marked \textbf{4} in \autoref{fig:mini-neural-flux})
\begin{fluxsh}
fn(n: usize, F) -> Vec<{`$\vlen$`: Vec<A> | `$\vlen \le n$`}>
\end{fluxsh}
Again, thanks to the compositionality of types,
the complex universally quantified closure
contracts required by classical Floyd-Hoare
style verifiers like Verus (\autoref{fig:mini-neural-verus})
are replaced with a simple quantifier free
refinement type that specifies that
\codeinline{init} must return a
\codeinline{Vec<A>} whose length
is at most \codeinline{n}.
Via \emph{parametricity}, refinement typing
can automatically instantiate the type variable
\codeinline{A} with the appropriate type
of the (inner) closure passed to \codeinline{init},
to guarantee that this suffices to verify
the postcondition of \codeinline{mk_weights}.
With this, \tflux can finally verify that all
modules are bounds-safe.

\subsection{Refinement Synthesis}

\tool is based on the key insight that we can
automate the synthesis of modular contracts by
combining two well-known ideas: \emph{refinement types} and
\emph{quantifier elimination}, each of which,
on its own, is not up to the task of modular
contract synthesis.
Quantifier elimination \cite{dilligPLDI12}
would be stymied by the contracts requiring
universal quantifiers such as \codeinline{forward}'s
precondition, \codeinline{mk_weights}'s postcondition
and the closure contracts for \codeinline{init}.
Refinement typing performs a whole-program
inference \cite{LiquidTypes} but cannot synthesize
the other contracts needed to verify
individual functions modularly.

\paragraph{Typing and Elimination.}
Next, we illustrate using our running example
how \tool combines typing and
elimination in a goal-directed manner to synthesize
modular contracts, in three steps.
\begin{enumerate}
  \item{\emphbf{Refinement Templates:}}
First, we introduce templates, which are simply
function types with \emph{Horn variables} representing
unknown refinements in the contracts
we want to synthesize. This reduces
the problems of synthesizing different kinds
of contracts, \ie, preconditions and postconditions,
into a unified problem of solving for the unknown
variables.
  \item{\emphbf{Horn Verification Conditions:}}
Second, we use refinement typing to generate a
\emph{Horn verification condition} (VC) for a
single module (function), whose satisfiability
implies that the module is safe.
Crucially, refinement typing decomposes reasoning
about collections, closures, and polymorphism into
simple \emph{quantifier-free} Horn VCs.
  \item{\emphbf{Quantifier Elimination:}}
Third, we use an off-the-shelf quantifier elimination
(QE) procedure, implemented in \zthree, to find appropriate
solutions for the Horn variables, which, when plugged
back into the templates, yield the desired modular contracts.
\end{enumerate}

\subsection{Synthesizing Preconditions: \codeinline{dot\_product}}
\label{sec:overview:inferring-dot-product}

First, let us see how we can use quantifier elimination to
synthesize preconditions \cite{dilligPLDI12}.
\paragraph{1. Refinement Template}
\tool begins by generating a \emph{refinement template}
for \codeinline{dot\_product} which contains the original
bounds-check error (\autoref{fig:mini-neural-flux}).
\begin{fluxsh}
fn(&Vec<f64>[@`\xlen{}`], &{Vec<f64>[@`\ylen{}`] | `$\wkvar_0$`(`\xlen{}`, `\ylen{}`)}) -> f64{`$v$`: `$\wkvar_1$`(`$v$`, `\xlen{}`, `\ylen{}`)}
\end{fluxsh}
The template is roughly the original function type of
\codeinline{dot\_product}, except that we have introduced
\emph{Horn Variables} \(\wkvar_0\) and \(\wkvar_1\)
to represent the unknown refinements at various positions
in the type.
Depending on whether the variable appears in an input
or output position, it will correspond to an unknown
precondition or postcondition, respectively.

\paragraph{2. Verification Condition}
Next, \tflux performs refinement type checking on
\codeinline{dot\_product} using the template
to generate a \emph{Horn verification condition}
(VC) \cite{sprite,flux}
\[
\fa{\xlen,~\ylen, i}
   {\sInt}
   {\wkvar_0(\xlen,~\ylen) \Rightarrow
     0 \le i \Rightarrow
     i < \xlen \Rightarrow
     0 \le \xlen \Rightarrow
     0 \le \ylen \Rightarrow
     i < \ylen}
\]
The VC (simplified for presentation)
is a logical formula that is satisfiable
when the sizes $\xlen$ and $\ylen$ of the vectors
\codeinline{x} and \codeinline{y} --- constrained
by the unknown precondition \(\wkvar_0\), and the
additional guards arising from the
loop bounds --- are such that the access \codeinline{y[i]}
is within bounds.
\tflux ignores the unknown precondition \(\wkvar_0\)
(treating it as if it were $\ttrue$),
though it does infer loop invariants in the VC.
Unfortunately, without a precondition this VC
is not satisfiable.

\paragraph{3. Quantifier Elimination}
So we need to find a solution for $\wkvar_0$
that satisfies the VC.
Crucially, we require this solution to
be over just \xlen and \ylen, as $i$ is
\emph{local} to the function, and is not
``in scope'' at the contract level.
Hence, we \emph{focus} the VC on \xlen and \ylen by
rearranging the binders to
\[
\fa{\xlen,~\ylen}
   {\sInt}
   {\wkvar_0(\xlen,~\ylen) \Rightarrow
   \fa{i}{\sInt}{
     0 \le i \Rightarrow
     i < \xlen \Rightarrow
     0 \le \xlen \Rightarrow
     0 \le \ylen \Rightarrow
     i < \ylen}
   }
\]
and then apply \emph{quantifier elimination} to the inner formula
to obtain the following \emph{assignment} for \(\wkvar_0\) that,
when substituted in, makes the VC \emph{valid}
\[
\wkvar_0(\xlen,~\ylen) \ \doteq\
  \xlen \le \ylen~\vee~\neg(0 \le \xlen)~\vee~\neg(0 \le \ylen)
\]
Finally, we \emph{prune} the disjuncts that make
the VC \emph{vacuously valid}, to obtain the final
solution, which plugged back into the template, yields
the synthesized contract for \codeinline{dot\_product}
in \autoref{fig:mini-neural-flux}.
\begin{fluxsh}
fn(&Vec<f64>[@`\xlen{}`], &{Vec<f64>[@`\ylen{}`] | `$\xlen \le \ylen$`}) -> f64
\end{fluxsh}

\subsection{Quantified Precondition: \codeinline{forward}}
\label{sec:overview:inferring-forward}

Next, let us see how \emph{types} help synthesize
``quantified'' preconditions for \codeinline{forward},
assuming we have already accepted the suggestion
for \codeinline{dot\_product} shown above.

\paragraph{1. Refinement Template}
First, \tool generates a template for \codeinline{forward}
\begin{fluxsh}
fn(&Vec<{`\rlen{}`: Vec<f64> | `$\wkvar_0(\rlen, \wlen, \ilen)$`}>[@`\wlen{}`], &{Vec<f64>[@`\ilen{}`] | `$\wkvar_1$(\ilen, \wlen)`})
  -> {`\olen{}`: Vec<f64> | `$\wkvar_2(\olen, \ilen, \wlen)$`}
\end{fluxsh}
Note that \tool gives the argument \codeinline{weights}
a template that exploits the
compositionality of types to specify that
\emph{every} (inner) vector $\rlen$ satisfies
the unknown condition $\wkvar_0(\rlen, \wlen, \ilen)$.

\paragraph{2. Verification Condition}
Now, refinement type checking produces the VC
$$
\begin{array}{l}
\fa{\wlen,~\len i}{\sInt} {\wkvar_1(\wlen, \ilen) \Rightarrow 0 \le \wlen \Rightarrow 0 \le \ilen \Rightarrow } \\
\quad \fa{\rowlen}{\sInt}{\wkvar_0(\rowlen, \wlen, \ilen) \Rightarrow 0 \leq \rowlen \Rightarrow \rowlen \leq \ilen} \\
\end{array}
$$
Notably, refinement typing assigns the variable
\inlineflux{row} the type of the \emph{inner}
vector from the template above, and hence,
in the VC, we are obliged to prove that
assuming $\rowlen$ is constrained
by the (unknown) refinement
$\wkvar_0(\rowlen, \wlen, \ilen)$,
the precondition of \codeinline{dot\_product}
(with the formals replaced by the arguments
at the call-site inside \codeinline{forward}),
namely $\rowlen \leq \ilen$, holds.

\paragraph{3. Quantifier Elimination}
This time, when we reorder the VC to \emph{focus}
on $\wkvar_0$ we get
$$
\begin{array}{l}
\fa{\wlen,~\len i, \rowlen}{\sInt} {\wkvar_0(\rowlen, \wlen, \ilen) \Rightarrow }
0 \le \wlen \Rightarrow 0 \le \ilen \Rightarrow 0 \leq \rowlen \Rightarrow \rowlen \leq \ilen \\
\end{array}
$$
Now, performing trivial quantifier elimination
(as no variables require eliminating) for $\wkvar_0$
yields
$$
\wkvar_0(\rowlen, \wlen, \ilen)\ \doteq\ \neg(0 \le \wlen)~\vee~\neg(0 \le \ilen)~\vee~\neg(0 \le \rowlen)~\vee~\rowlen  \le \ilen
$$
which, upon pruning the first three vacuous
disjuncts, yields the following synthesized
contract for \codeinline{forward} in
\autoref{fig:mini-neural-flux}
which requires \emph{every} row of
the weight matrix to be compatible with \codeinline{input}
\begin{fluxsh}
fn(&Vec<{`\rlen{}`: Vec<f64> | `$\rlen \le \ilen$`}>, &Vec<f64>[@`\ilen{}`]}) -> Vec<f64>
\end{fluxsh}

\subsection{Quantified Postconditions: \codeinline{mk\_weights}}
\label{sec:overview:inferring-postconditions}
We conclude our overview by illustrating how
the type-and-eliminate method generalizes
to synthesizing \emph{postconditions}.
Suppose that the programmer has accepted the previous contracts.

\paragraph{1. Refinement Template}
\tool produces the following templates
for \codeinline{mk\_weights} and \codeinline{run}
\begin{fluxsh}
fn mk_weights(`$i$`:usize, `$o$`:usize{`$\wkvar_0(i, o)$`})
      -> {`$b_0$`:Vec<{`$b_1$`:Vec<f64> | `$\wkvar_2(b_1,b_0,i,o)$`}> | `$\wkvar_1(b_0, i, o)$`}
fn run(&Vec<f64>[@`\ilen`], &{Vec<f64>[@`\olen`] | `$\wkvar_3(\olen, \ilen)$`)
      -> {`v`:Vec<f64> | `$\wkvar_4(v, \olen, \ilen)$`}
\end{fluxsh}

\paragraph{2. Verification Condition}
Next, using the above templates, \tool
does refinement typing on the body of
\codeinline{run} to produce the (simplified)
VC, where %
\ilen is \codeinline{inputs.len()},
\olen is \codeinline{outputs.len()},
and $b_0$, $b_1$ respectively are the sizes
of the outer and inner vectors from the
call to \codeinline{mk\_weights}:
$$
\begin{array}{l}
\fa {\ilen,\olen, b_0, b_1} {\sInt} {}
{
    0 \leq \ilen \Rightarrow
    0 \leq \olen \Rightarrow
    0 \leq b_0 \Rightarrow
    0 \leq b_1 \Rightarrow
} \\
\quad
{
    \wkvar_3(\ilen, \olen) \Rightarrow
    \wkvar_1(b_0, \ilen, \olen) \Rightarrow
    \wkvar_2(b_1, b_0, \ilen, \olen) \Rightarrow
} \\
\quad \quad b_1 \le \ilen \\
\end{array}
$$
The VC stipulates that if we \emph{assume} that each row
$b_0$ of the matrix returned by \codeinline{mk\_weights}
satisfies the (unknown) $\wkvar_2(b_1, b_0, \ilen, \olen)$,
the input refinement for the inner vector at the call to
\codeinline{forward} with the formals replaced with the
actuals at the call-site, then $b_1 \leq \ilen$ must hold.

\paragraph{3. Quantifier Elimination}
This time, upon focusing the VC upon $\wkvar_2$ and
performing trivial quantifier elimination, we get
the solution
\[
\wkvar_2(b_1, b_0, \ilen, \olen) \ \doteq\
    \neg(0 \le \ilen)~\vee~\neg(0 \le \olen)~\vee~\neg(0 \le b_0) ~ \vee~\neg(0 \le b_1)~ \vee~b_1 \le \ilen
\]
After pruning the (first four) vacuous disjuncts, and plugging the
solution back into the template, we get the following contract that
stipulates an implicitly quantified postcondition for \codeinline{mk\_weights}
\begin{fluxsh}
fn mk_weights(`$i$`:usize, `$o$`:usize) -> Vec<{`$b_1$`:Vec<f64> | `$b_1 \le i$`}>
\end{fluxsh}

\subsection{Polarization: Contracts vs. Invariants} \label{sec:overview:polarization}

The astute reader may observe that the VCs in our examples so far are
\emph{recursion-free} --- no Horn variable recurs in its own derivation ---
and so admit solutions via approaches such as \citep{multi-abduction}.
In general, however, programs require inductive invariants, which make the
Horn constraints recursive.
Recall \codeinline{dot\_product} from \Cref{fig:mini-neural-flux}:
QE suffices in this example as the loop guard \codeinline{i < x.len()}
is strong enough to synthesize an appropriate contract.
But if we change the code slightly and use a
\codeinline{for i in 0..x.len()} loop instead of a
\codeinline{while}, \tflux generates the following VC
\begin{equation}\label{eq:mod-dot-product}
\newcommand{\I}{\hspace{1em}}
\begin{array}{l}
\forall \xlen, \ylen.~\wkvar_0(\xlen, \ylen) \wedge \xlen \ge 0 \wedge \ylen \ge 0 \Rightarrow \\
\I \kvar_0(0, \xlen, \xlen) \\
\I \wedge\ \forall \rstart, \rend.~\kvar_0(\rstart, \rend, \xlen) \wedge \rstart < \rend \Rightarrow \\
\I \I \I \rstart < \xlen\ \wedge\ \rstart < \ylen \ \wedge\ \kvar_0(\rstart+ 1, \rend, \xlen) \\
\end{array}
\end{equation}
Here $\rstart$ and $\rend$ denote the start and end of the
\emph{range iterator} updated inside the loop, and
$\kvar_0$ is a Horn variable representing its invariant.
We must find an assignment for $\wkvar_0$ that implies \(\rstart < \ylen\),
but we no longer have an explicit guard establishing \(\rstart < \xlen\),
thus QE alone is insufficient: we must also
simultaneously infer the inductive invariant $\rend = \xlen$.

\paragraph{Why not an existing solver?}
State-of-the art synthesizers like \hornspec~\citep{hornspec}
promise to find a \emph{maximal} solution to such a system of
cyclic constrained Horn clauses, \ie, one in which no individual
variable can be weakened further.
This appears attractive in the modular setting, as it suggests
contracts with weaker assumptions.
However, maximality in \hornspec's sense does not always yield useful
contracts.
Consider the code on the left in \cref{fig:maximality-example} for which
\tflux generates the VC on the right.
There are \emph{two} maximal solutions $S_1$ and $S_2$ for the variables $\wkvar_0$ and $\kvar_0$.
$$
S_1 \doteq [ \wkvar_0 \mapsto \lambda n.~n = 0,\ \kvar_0 \mapsto \lambda(i, n).~ \ttrue]
\quad
\quad
\quad
S_2 \doteq [ \wkvar_0 \mapsto \lambda n.~\ttrue,\ \kvar_0 \mapsto \lambda(i, n).~ i \le n]
$$
These solutions are \emph{incomparable}
if, like \hornspec, we do not distinguish
between the two Horn variables $\wkvar_0$
and $\kvar_0$.
Each solution weakens one variable while
strengthening the other, so both are
maximal in \hornspec's sense, and
\hornspec may return \emph{either}.
In fact, the objective of finding
a maximal solution is unattainable
in theory: as deciding whether
a solution is maximal is
undecidable~\citep{optimal-chc}.
In practice \hornspec fares no better,
frequently timing out on our benchmarks~(\cref{sec:eval:hornspec}).

\paragraph{Polarization}
\tool uses \emph{polarization} to formalize
the intuition that these solutions are not
equally \emph{desirable}.
$S_1$ requires $n = 0$, an unnecessarily
restrictive precondition, whereas $S_2$
uses the invariant $i \le n$,
to prove the function safe without requiring any
preconditions at all!
Crucially, polarization lets us first partition
the variables into \emph{external} (contract) variables
and \emph{internal} (invariant) variables, and then
require that the internal $\kvar_0$
should be strengthened so that the external $\wkvar_0$
can be weakened to synthesize permissive contracts.
Under this refined objective $S_2$ dominates $S_1$; but
lacking polarization, \hornspec weakens all variables
uniformly, and hence can miss the desired contract.

\paragraph{Breaking the cycle}
Polarization lets us synthesize the desirable contract by
decoupling the solving of internal and external variables
in two steps.
First, we need a strongest solution for the internal variables;
and lucky for us, \tflux already computes this
via a \emph{least-fixpoint} computation
with respect to a lattice of predicates.
For the VC in \cref{eq:mod-dot-product}, this computation
solves the internal variable $\kvar_0(\rstart, \rend, \xlen) \doteq \rend = \xlen$.
Second, we replace the internal variable
with its solution to get a residual constraint \emph{only}
over the external contract variable $\wkvar_0$, to which we
can now apply quantifier elimination exactly as before
to obtain the weakest solution $\wkvar_0(\xlen, \ylen) \doteq \xlen \le \ylen$.
In \cref{sec:formal} we justify this approach: reusing the strongest
solution for the internal variables \(\kvar\) from \tflux is \emph{sound},
even though the VC is not satisfied by it alone.
We further show that it is \emph{desirable}:
stronger internal solutions yield weaker, more permissive contracts
(\Cref{thm:mono}), explaining why \tool's least-fixpoint internal
solutions improve the effectiveness of its contract synthesis.

\begin{figure}
\begin{minipage}[t]{0.58\linewidth}
\begin{fluxsh}
fn silly(n: {usize[@`$n$`] | `$\wkvar_0(n)$`}) {
    let mut i = 0;
    while i < n { i += 1;}
    assert(i == n);
}
\end{fluxsh}
\end{minipage}%
\begin{minipage}[t]{0.39\linewidth}
\newcommand{\I}{\hspace{1em}}
\[
\begin{array}{l}
\forall n.~ \wkvar_0(n)\ \wedge\ (n \ge 0) \Rightarrow \\
\I \kvar_0(0, n) \\
\I \wedge \forall i.~ \kvar_0(i, n) \Rightarrow \\
\I \I \neg(i < n) \Rightarrow (i = n) \\
\I \I (i < n) \Rightarrow \kvar_0(i + 1, n) \\
\end{array}
\]
\end{minipage}
\caption{An example demonstrating a function \codeinline{silly} (left)
  and its corresponding VC (right) which admits two maximal solutions,
  only one of which is desirable.
}
\label{fig:maximality-example}
\end{figure}

\section{Syntax}\label{sec:constraints}

\begin{figure}[t!]
\[
\begin{array}{rrll}
\multicolumn{4}{c}{
  \textbf{\textit{Binders}} \quad x, y, z, \ldots \in \varty
  \quad \textbf{\textit{Internal Vars}} \quad  \kvar \in \intvarty
  \quad \textbf{\textit{External Vars}} \quad \wkvar \in \extvarty
} \\[6pt]
\textbf{\textit{Refinements}} & \reftty \ni r ::= & \text{varies} \ldots & \\
\textbf{\textit{Predicates}}  & \predty \ni p, q ::= & r                    & \text{refinements} \\
                              &   |   & \kvar(\yargs)        & \text{Internal Horn application} \\
                              &   |   & \wkvar(\yargs)       & \text{External Horn application} \\
\textbf{\textit{External Predicates}}  & \extlpredty \ni \extl{p}, \extl{q} ::= & r     & \\
                              &   |   & \wkvar(\yargs) \vee \extl{p} & \\
\textbf{\textit{Constraints}} & \cstrty \ni c ::= & \forall \many{x}. \many{p} \Rightarrow p & \\
\textbf{\textit{External Constraints}} & \extcstrty \ni \extl{c} ::= & \forall \many{x}. \many{\extl{p}} \Rightarrow r & \\
\textbf{\textit{Atomic Constraints}} & \conjcstrty \ni \conj{c} ::= & \forall \many{x}. \many{r} \Rightarrow r & \\
\end{array}
\]
\caption{Syntax of Refinements, Predicates and Horn Constraints. }
\label{fig:syntax}
\end{figure}

\autoref{fig:syntax} summarizes the syntax of
Horn Constraints used to synthesize contracts.
We represent Horn constraints as
logical implications between conjunctions of
\emph{predicates} and concrete \emph{refinements}.

\paragraph{Refinements}
A refinement \(r\) is a quantifier-free statement
which we require to come from a decidable logic
(\eg linear integer arithmetic).

\paragraph{(Internal) Horn Variables}
Refinement typing uses \emph{Horn} variables
to represent unknown refinements \cite{sprite}.
Previous work on refinement typing has used
\emph{internal} variables \(\kvar(\yargs)\)
to represent unknown relations on arguments
\(\yargs\), which are placeholders for internal
refinements that must be synthesized,
\eg corresponding to loop-invariants,
or polymorphic instantiation.

\paragraph{External Horn Variables}
We introduce \emph{external} Horn variables \(\wkvar(\yargs)\),
that are similar to the regular (\emph{internal}) variables $\kvar$,
but which represent the unknown refinements in modular contracts.
The key distinction between the two lies in how the two kinds
of variables are solved.
Internal variables are solved using an existing
least fixpoint algorithm~\cite{LocalRefinement}.
However, we cannot use a least fixpoint computation to
solve the external variables as the least fixpoint would
simply be $\tfalse$ giving us the rather strong (\ie useless)
contract that the function must \emph{never} be called!
Instead, we aim to find the \emph{weakest} solutions
to the external variables, corresponding
to the most \emph{permissive} contracts, which nevertheless
allow modular verification.

\paragraph{Predicates}
A \emph{predicate} $p$ is either a concrete refinement $r$,
or an internal horn application $\kvar(\many{y})$,
or an external horn application $\wkvar(\many{y})$.
An \emph{external} predicate $\extl{p}$ is a
disjunction of external horn applications and
a concrete refinement, \ie of the form
$\wkvar_1(\many{y_1}) \vee (\wkvar_2(\many{y_2}) \vee \cdots \vee r)$.
An \emph{atomic} predicate $\conj{p}$ is either
a concrete refinement or a single external horn
application.

\paragraph{Constraints}
A Horn Constraint\footnote{Also known in the literature as a (Constrained) Horn Clause.} \cite{horn1} $c$ is of the form
$\forall{\many{x}}. \many{p} \Rightarrow p$, comprising three elements:
\begin{enumerate}
  \item A sequence of universally \emph{bound variables} $\many{x}$,
  \item A sequence\footnote{
        By default, we interpret this to mean the conjunction
        of all the predicates; we write \(\vee \many p\) for the disjunction.
        }
        of predicates $\many{p}$, called the constraint's \emph{body}, and
  \item A single predicate $p$, called the constraint's \emph{head}.
\end{enumerate}

An \emph{external} constraint $\extl{c}$ is of the form
$\forall \many{x}. \many{\extl{p}} \Rightarrow r$, \ie
one which only has external predicates in its body,
and a concrete refinement for its head.
An \emph{atomic} constraint $\conj{c}$ is one of the form
$\forall \many{x}. \many{r} \Rightarrow r$, \ie
one which only has atomic predicates in its body,
and a concrete refinement for its head.

Note that several refinement type checkers generate constraints
which are nested \emph{conjunctions} of the above preserving the lexical
scoping of variables in the program~\cite{sprite,flux}.
However, for simplicity of exposition, except for some figures,
we assume that constraints
have been \emph{flattened} out into a normal form comprising the
binders, followed by the body, followed by the head \cite{horn1}.

\paragraph{Assignments}
An internal (resp. external) Horn \emph{assignment}
$\sol$ is a mapping from Horn variables to concrete refinements.
For example, an assignment
\(
\sol \ \doteq\ \{ \kvar \mapsto \lambda~x. 10 < x,
                 \wkvar \mapsto \lambda~x, y. x < y \}
\)
maps the internal $\kvar$ to an assignment denoting
that $\kvar$ is the (unary) relation containing the
set of  positive integers, and the external $\wkvar$
is the (binary) relation of numbers where the first is
strictly smaller than the second.
We decompose a solution \(\sol = \ksol \uplus \wsol\)
as internal (\(\ksol\)) and external (\(\wsol\)) solutions.

\paragraph{Application}
\emph{Applying} an assignment to a constraint substitutes
all inference variables with their instantiated solutions,
yielding a plain (universally quantified) logical formula.
For example, consider
$$ \{ \forall x, y.\ (100 < x \wedge \wkvar(x, y)) \Rightarrow \kvar(y),
   \forall z. \kvar(z) \Rightarrow 5 < z \} $$
Upon \emph{applying} the solution $\sol$ we get the \emph{valid} logical
formulas
$$ \{ \forall x, y.\ (100 < x \wedge x < y) \Rightarrow 10 < y,
\forall z. 10 < z \Rightarrow 5 < z \} $$

\paragraph{Satisfaction}
We say that a set of constraints $\many{c}$ is \emph{satisfiable} if
there exists an assignment $\sol$ which when applied to $\many{c}$
renders each constraint \emph{valid}.

\section{Polarized Refinement Synthesis} \label{sec:algo}

\tool's modular contract synthesis procedure executes
the following steps, summarized in \cref{fig:algo:top}.

\begin{figure}[t]
$$\begin{array}{l}
\toprule
\kwDef\ \Hints(\many{c}) \rightarrow \many{\HintTy} \doteq \\
\quad [ \MkHint(\extl{c}, \wkvar, \many{y}) ~|~ \extl{c} \in \Fixpoint(\many{c}), \wkvar(\many{y}) \in \WkVars(\extl{c}) ]
\\[0.1in]
\bottomrule
\end{array}$$
\caption{Goal-directed algorithm $\Hints$ for synthesizing refinement hints.}
\label{fig:algo:top}
\end{figure}

\begin{description}
\item{\emphbf{Step 1: Refinement Typing}} (\S~\ref{sec:algo:typing})
    In the first step, we carry out modular, \ie per-function
    refinement typing, using \emph{external} Horn variables
    to represent the unknown refinements for function input and output
    types, and \emph{internal} Horn variables
    for all others,
    \ie loop invariants and polymorphically instantiated
    refinements.
    This process generates a set of Horn
    constraints $\many{c}$ together with a map from each
    external Horn variable $\wkvar$ to the source level
    type position for which it was generated.

\item{\emphbf{Step 2: Internal Solving}} (\S~\ref{sec:algo:internal})
    Next, we invoke an off-the-shelf Horn solver,
    denoted as \Fixpoint, which takes as input
    the set of constraints $\many{c}$ computed in
    the first step.
    \Fixpoint\ uses predicate abstraction to
    compute the strongest solution for the
    \emph{internal} Horn variables $\kvar$
    \cite{LiquidTypes}, and returns as
    output a set of unsatisfied \emph{external}
    constraints $\many{\extl{c}}$, where after
    plugging in the internal solution,
    the resulting VC is \emph{not} valid.

\item{\emphbf{Step 3: External Solving}} (\S~\ref{sec:algo:external})
   If the set of unsatisfied external constraints
   is empty, the program verifies and we are done.
   Otherwise, we invoke the \emph{external solver}
   $\Hints$, summarized in \autoref{fig:algo}, which
   synthesizes candidate solutions for the external
   variables $\wkvar$, which we then combine with
   the source level map from Step~1 to report
   hints to the programmer.
\end{description}

\begin{figure}
\begin{fluxsh}[numbers=left]
fn matmul(m: &Vec<Vec<f64>{`$\rlen{:}\; \wkvar_0(\rlen,\mlen,\xlen)$`}>[@`$\mlen$`],
          x: &Vec<f64>[@`$\xlen$`]) -> Vec<f64> {
    let mut res = Vec::new();
    for i in 0..m.len() {
        let mut sum = 0.0;
        let r = &m[i];             `\label{line:matmul-index}`
        for j in 0..x.len() {
            sum += r[j] * x[j];
        }
        res.push(sum);
    }
    res
}
\end{fluxsh}
\caption{An example program performing matrix multiplication on a matrix \(m\)
  with a vector \(x\). For sake of demonstration,
  we give it a signature with just a
  single external inference variable,
  though if left unannotated \tool would place several.
}
\label{fig:matmul}
\end{figure}

\paragraph{Example: Matrix-Vector Multiplication}
We describe our procedure using the program
in \cref{fig:matmul}, which implements matrix-vector
multiplication by iterating over the rows of the
input matrix \(m\) and computing the dot product
of each row with the input vector \(x\).
To verify all vector accesses are within bounds,
the function requires that \emph{each} input row
\(r\) has length greater than or equal to that of \(x\).
The code is similar to \dotprod from \cref{sec:overview},
but we have deliberately used a more idiomatic
\inlineflux{for x in} loop, which goes through
Rust's \inlineflux{Iterator} trait that hides
the exact bound guard on the loop index, requiring
the use of an internal Horn variable to infer it.

\subsection{Step 1: Refinement Typing}\label{sec:algo:typing}

We start by generating a \emph{refinement template} for \matmul
with an external Horn variable representing the unknown refinement
that each nested vector in the input matrix must satisfy.
\begin{fluxsh}
fn(&Vec<Vec<f64>{`$\rlen{:}\; \wkvar_0(\rlen,\mlen,\xlen)$`}>[@`$\mlen$`], &Vec<f64>[@`$\xlen$`]) -> Vec<f64>
\end{fluxsh}
For simplicity of exposition, we generate a template
with a single external Horn variable.
In practice \tool typically places one at each
position where a refinement can occur.
Then, we apply standard refinement type checking
rules to generate a verification condition (VC)~\cite{sprite}.
In our implementation, we use the rules implemented
by \tflux unmodified~\citep{flux,generic-refinement-types}.

\paragraph{Example: Verification Conditions}
\cref{fig:matmul-constraint-solving} shows, on the left, a simplified version of the
VC generated for \matmul.
The VC corresponds to a set of Horn constraints represented as nested conjunctions.
Crucially, the VC contains both the external variable $\wkvar_0$ from the template
and internal variables $\kvar_0,\ \kvar_1,$ and $\kvar_2$.
Internal variables are generated by refinement type checking to represent loop
invariants and instantiated polymorphic refinements.
In particular, $\kvar_0$ and $\kvar_1$ correspond respectively to the outer and inner
loop invariants, and $\kvar_2$ is generated
at the index operation in \cref{line:matmul-index} to instantiate
the polymorphic type of the inner vector.

\subsection{Step 2: Solving Internal Horn Variables} \label{sec:algo:internal}
Next, we give the VC to the $\Fixpoint$ Horn solver.
To solve the internal variables, \Fixpoint first classifies them
into non-cut and cut variables~\citep{LocalRefinement}.
Non-cut variables are solved via forward reasoning
by propagating the \emph{strongest} possible solution.
In our example, $\kvar_2$ is classified as non-cut and solved
by propagating the precondition $\wkvar_0(\rlen,\mlen,\xlen)$.
The remaining cut variables are solved via predicate abstraction,
computing the strongest solution as a conjunction of predefined
templates~\citep{LiquidTypes}.
In the example, $\kvar_0$ and $\kvar_1$ are solved this way using
the template for equality, yielding the assignment
$$
\sigma \doteq \{ \kvar_0 \mapsto \lambda a.~a = \mlen, \kvar_1 \mapsto \lambda a.~a = \xlen, \kvar_2 \mapsto \lambda a.~\wkvar_0(a,\mlen,\xlen) \}
$$
Intuitively, the solution for $\kvar_0$ and $\kvar_1$ state that
the bounds for the outer and inner loops (hidden by the for-range loops)
correspond exactly to the number of rows and columns respectively.

\begin{figure}
\newcommand{\I}{\hspace{1em}}
\definecolor{hk0}{HTML}{FDE8CD}  %
\definecolor{hk1}{HTML}{D4E8FC}  %
\definecolor{hk2}{HTML}{F5D5E8}  %

\newcommand{\hlA}[1]{\colorbox{hk0}{\hspace{-2pt}$#1$\hspace{-2pt}}}
\newcommand{\hlB}[1]{\colorbox{hk1}{\hspace{-2pt}$#1$\hspace{-2pt}}}
\newcommand{\hlC}[1]{\colorbox{hk2}{\hspace{-2pt}$#1$\hspace{-2pt}}}

\begin{minipage}{0.49\linewidth}
$
\small
\begin{array}{@{}l@{}}
\forall {\mlen,\xlen,i,\imax,\rlen}. \\
\I \xlen \geq 0 \wedge {\hlA{\kvar_0(\mlen)} \wedge \hlA{\kvar_0(\imax)} \wedge i < \imax \Rightarrow} \\
\I\I        (i < \mlen) \\
\I\I \wedge \forall \rlen.~ \wkvar_0(\rlen,\mlen,\xlen) \Rightarrow \hlC{\kvar_2(\rlen)} \\
\I\I \wedge \forall \rlen.~ \hlC{\kvar_2(\rlen)} \Rightarrow \\
\I\I\I       \hlB{\kvar_1(\xlen)} \\
\I\I\I \wedge\forall {j,\jmax}.~ \hlB{\kvar_1(\jmax)} \Rightarrow \\
\I\I\I\I \neg(j < \jmax) \Rightarrow \hlA{\kvar_0(\imax)} \\
\I\I\I\I \wedge\;(j < \jmax) \Rightarrow \\
\I\I\I\I\I j < \rlen \wedge\; j < \xlen \wedge \hlB{\kvar_1(\jmax)} \\
\end{array}
$
\end{minipage}%
\begin{minipage}{0.49\linewidth}
$
\small
\begin{array}{@{}l@{}}
\forall {\mlen,\xlen,i,\imax}.\\
\I \xlen \geq 0 \wedge \hlA{\mlen = \mlen} \wedge \hlA{\imax = \mlen} \wedge i < \imax \Rightarrow \\
\I\I (i < \mlen) \\
\I\I \wedge \forall \rlen.~\wkvar_0(\rlen,\mlen,\xlen) \Rightarrow \hlC{\wkvar_0(\rlen,\mlen,\xlen)} \\
\I\I \wedge \forall \rlen.~\hlC{\wkvar_0(\rlen,\mlen,\xlen)} \Rightarrow \\
\I\I\I \hlB{(\xlen = \xlen)} \\
\I\I\I \wedge \forall {j,~\jmax}.~ \hlB{\jmax = \xlen} \Rightarrow \\
\I\I\I\I \neg(j < \jmax) \Rightarrow \hlA{\imax = \mlen} \\
\I\I\I\I \wedge (j < \jmax) \Rightarrow  \\
\I\I\I\I\I \redsquiggly{j < \rlen} \wedge j < \xlen \wedge \hlB{\jmax = \xlen} \\
\end{array}
$
\end{minipage}
\caption{
  A simplified VC for the program in \cref{fig:matmul} (left),
  alongside the same VC with the solution
  from \Fixpoint\xspace substituted (right).
  We highlight the occurrences of the different internal Horn variables and their
  solutions, as well as the unsatisfied head $j < \rlen$.
  As part of the simplification, we elide most predicates enforcing
  non-negativity for unsigned integers (\eg \(\mlen \ge 0\)).
}
\label{fig:matmul-constraint-solving}
\end{figure}

\begin{figure}[t]
$$\begin{array}{l}
\toprule
\kwDef\ \Fixpoint(\many{c}) \rightarrow \many{\extcstrty} : \\
\quad \text{Returns unsatisfiable constraints from $\many{c}$, solved to be over external $\wkvar$ only} \\[0.1in]

\kwDef\ \QuantElim(\conj{c}) \rightarrow \reftty : \\
\quad \text{Returns quantifier-free refinement equivalent to $\conj{c}$} \\[0.1in]

\kwDef\ \WkVars(\extl{c}) \rightarrow \many{(\extvarty, \many{\varty})} : \\
\quad \text{Returns all external Horn applications $\wkvar(\many{y})$ in $c$} \\[0.1in]

\kwDef\ \Cubes(r) \rightarrow \many{\reftty} : \\
\quad \text{Returns the cubes of $r$ after converting it to DNF} \\[0.1in]

\kwDef\ \SmtValid(c) \rightarrow \mathsf{Bool} : \\
\quad \text{Returns $\ttrue$ iff the $c$ is a valid formula without Horn variables} \\[0.1in]

\bottomrule
\end{array}$$
\caption{Types and Descriptions of Helper procedures used by $\Hints$}
\label{fig:algo:helper}
\end{figure}

\subsection{Step 3: Solving External Horn Variables} \label{sec:algo:external}
\cref{fig:matmul-constraint-solving} shows on the right the original VC
with the solutions for internal variables substituted in.
This VC corresponds to a set of external constraints (\extl{c}) expressed compactly
as nested conjunctions.
As part of the \Fixpoint result, we obtain a set of \emph{unsatisfied}
external constraints --- those for which the solution to the internal
variables is not strong enough to make them valid.
For each unsatisfied external constraint, we proceed to synthesize a
refinement hint.
In our example, all but one constraint is discharged by the solution
to the internal variables; the only one remaining
is the constraint with $j < \rlen$ in the head.
In flattened form, this external constraint is the following (omitting preconditions
unrelated to the conclusion):
\[
\newcommand{\I}{\hspace{1em}}
\begin{array}{l}
\forall {\mlen,\xlen,\rlen,i,\imax,j,\jmax}. \\
\I\cdots \wedge \xlen \geq 0 \wedge \wkvar_0(\rlen,\mlen,\xlen) \wedge \jmax = \xlen \wedge j < \jmax \Rightarrow j < \rlen
\end{array}
\]

\begin{figure}[t]
$$\begin{array}{l}
\toprule
\kwDef\ \MkHint(\extl{c}, \wkvar, \many{y}) \rightarrow \HintTy \doteq
\TheHint(\wkvar, \many{y}, \vee \many{r}) \\
\quad \kwWhere \\
\quad \quad
\begin{array}{lcl}
r_e      & = & \Hint(\extl{c}, \wkvar, \many{y}) \\
\many{r} & = & \PruneVacuous(\extl{c}, r_e) \\
\end{array} \\[0.1in]
\midrule
\kwDef\ \Hint(\extl{c}, \wkvar, \many{y}) \rightarrow \reftty \doteq
\QuantElim(\forall{\many{z}}.\ \many{r} \Rightarrow r) \\
\quad \kwWhere \\
\quad \quad
\begin{array}{lcl}
\forall \many{x}. \many{r} \Rightarrow r & = & \Focus(\extl{c}) \\
\many{z} & = & \many{x} - \many{y} \\
\end{array} \\[0.1in]
\midrule
\kwDef\ \Focus(\extl{c}) \rightarrow \conjcstrty \doteq
\forall \many{x}.\many{r} \Rightarrow r \\
\quad \kwWhere \\
\quad \quad
\begin{array}{lcl}
\forall \many{x}. \many{\extl{p}} \Rightarrow r & = & \extl{c} \\
\many{r}    & = & [ \FocusP(\extl{p}) ~\mid~ \extl{p} \in \many{\extl{p}} ] \\
\end{array} \\[0.2in]
\kwDef\ \FocusP(\extl{p}) \rightarrow \reftty \doteq \\
\quad \kwCaseOf{\extl{p}} \\
\quad \quad
\begin{array}{lcl}
    r   & \rightarrow & r \\
    \_  & \rightarrow & \ttrue \\
\end{array} \\[0.1in]
\midrule
\kwDef\ \PruneVacuous(\extl{c},\ r) \rightarrow \many{\reftty} \doteq \\
\quad [ r_1 ~\mid~ r_1 \in \Cubes(r), \neg \SmtValid(\forall{\many{x}}.\ (\many{r} \wedge r_1 ) \Rightarrow \tfalse)] \\
\quad \kwWhere \\
\quad \quad
\begin{array}{lcl}
\forall \many{x}. \many{r} \Rightarrow s & = & \Focus(\extl{c}) \\
\end{array}
\\[0.1in]
\bottomrule
\end{array}$$
\caption{Goal-directed algorithm for synthesizing refinement hints from unsatisfied constraints.
        }
\label{fig:algo}
\end{figure}

\paragraph{Synthesizing a Refinement Hint ($\MkHint$)}
\cref{fig:algo} summarizes our procedure $\MkHint$
that, takes as input
(1)~an unsatisfied external constraint $\extl{c}$,
(2)~an external Horn variable $\wkvar$ appearing in $\extl{c}$, and
(3)~the list of variables $\wkvar$ is applied to.
It synthesizes a candidate solution for $\wkvar$
in three steps.
\begin{enumerate}
\item
First, it calls \(\Hint\),
which starts by using $\Focus(\extl{c})$ to strip the external
Horn applications from the body, yielding an atomic constraint
with bound variables $\many{x}$, concretized body
$\many{r}$, and head $r$.

\item
Second, \(\Hint\) applies $\QuantElim$ to eliminate the
\emph{non-hint} variables $\many{z} = \many{x} - \many{y}$,
obtaining a quantifier-free refinement $r_e$ over $\many{y}$
that is equivalent to the original constraint projected
onto the arguments of $\wkvar$.

\item
Third, it calls $\PruneVacuous$ to decompose $r_e$
into cubes and discard any that are vacuous in the context of the
concretized body $\many r$, yielding a set of refinements $\many{r}$.
\end{enumerate}
The procedure returns $\TheHint(\wkvar, \many{y}, \vee\many{r})$,
a hint that proposes the disjunction of the surviving cubes
as a candidate solution for the unknown contract refinement
for $\wkvar$.

\paragraph{Concretize Refinements ($\Focus$)}
Given an external constraint $\extl{c}$ of the form
${\forall \many{x}.\ \many{\extl{p}} \Rightarrow r}$,
$\Focus$ extracts the \emph{concrete} portion of each body
predicate by applying $\FocusP$ pointwise.
$\FocusP$ maps a concrete refinement $r$ to itself,
and maps any external Horn application $\wkvar(\many{y})$ --- whose
solution is unknown --- to $\ttrue$, thereby discarding it together
with the rest of the disjuncts in the clause.
The result is an atomic constraint $\forall \many{x}.\many{r} \Rightarrow r$
in which every predicate in the body is a concrete refinement,
retaining all the ground information from $\extl{c}$ while
eliminating the unknown external variables.
Calling $\Focus$ on the failing constraint in the example yields
\[
\newcommand{\I}{\hspace{1em}}
\begin{array}{l}
\forall {\mlen,\xlen,\rlen,i,\imax,j,\jmax}.~\cdots \wedge \xlen \geq 0 \wedge \jmax = \xlen \wedge j < \jmax \Rightarrow j < \rlen
\end{array}
\]

\paragraph{Quantifier Elimination ($\QuantElim$)}
We do quantifier elimination on the focused constraint projected into
the arguments \(\many y\) of the external variable \(\wkvar\).
For the failing constraint in our example, we issue the query
\[
\newcommand{\I}{\hspace{1em}}
\begin{array}{l}
\QuantElim(\forall {i,\imax,j,\jmax}.~\cdots \wedge \xlen \geq 0 \wedge \jmax = \xlen \wedge j < \jmax \Rightarrow j < \rlen)
\end{array}
\]
The query yields the following quantifier-free formula (eliding disjuncts from omitted preconditions)
\[
\begin{array}{l}
\cdots \vee \neg(\xlen \geq 0) \vee \rlen \ge \xlen
\end{array}
\]

\paragraph{Discarding Infeasible Cubes ($\PruneVacuous$)}
$\PruneVacuous$ takes the same external constraint \(\extl c\) and the
quantifier-free refinement $r$ obtained by eliminating $\many{z}$.
It concretizes it again to get its arguments \(\many x\)
and the concrete predicates in its body \(\many r\).
It converts $r$ into disjunctive normal form and returns only
those cubes $r_1 \in \Cubes(r)$ that are \emph{non-vacuous},
\ie for which the conjunction of the concretized body with $r_1$
does not imply $\tfalse$.
This ensures the proposed candidate solutions are
consistent with the concrete hypotheses already in
the constraint, avoiding cluttering hints with
cubes which immediately
render the calling context unsatisfiable.
In the example, $\PruneVacuous$ filters out all disjuncts save
$\rlen \ge \xlen$ which is presented as a hint to the user.

\subsection{Formal Properties}\label{sec:formal}

Next, we prove that our refinement synthesis procedure
is sound, locally complete, and present a monotonicity
result that justifies the use of the strongest solution
for the internal variables.

\paragraph{Queries and Non-Queries}
A constraint is a \emph{query} if its head
is a concrete refinement $r$ (as opposed to
a $\kvar$-application).
Any set of constraints \(\constrs\) can be
partitioned into sets ${\constrs = \rconstrs \uplus \kconstrs}$
respectively containing the queries and non-queries of $\constrs$.

\paragraph{Internal, Optimistic, and Synthesized Solutions}
An \emph{optimistic assignment} $\wsoltrivial$ is
the assignment that maps every external variable
to $\ttrue$.
An assignment $\ksol$ for the internal variables
is an \emph{internal solution} for $\constrs$
if for each non-query ${\constr \in \constrs}$
we have $\ksol \cup \wsoltrivial \models \constr$.
We define the \emph{synthesized solution}
for $c$ and $\wkvar_0(\yargs)$ as
$\wsoltrivial[\wkvar_0 \mapsto \lambda \yargs.~\Hint(c,\wkvar_0, \yargs)]$
\ie which maps $\wkvar_0$ to the external solution
and all other external variables to $\ttrue$.

In the sequel, we require that external variables
only appear \emph{either} in the bodies of constraints
\emph{or} in the heads of constraints, but not both.
Under this requirement, we only consider
external variables in bodies,
as the optimistic assignment
trivially satisfies external variables in heads.

Since our external variables come from function signatures,
they will always satisfy this requirement unless the
function is recursive.
Recursive occurrences are not a problem for internal variables:
\tflux already uses internal variables for loop invariants,
which appear in both bodies and heads.
Thus, a recursive function can be treated as a loop
by wrapping it in a nonrecursive function
that forwards its arguments to it.
The external variables on the wrapper would satisfy our constraint,
appearing
only in bodies (for the inputs)
or only in heads (for the return),
while the variables on the recursive function would become internal,
exactly like those of a loop.

\paragraph{Soundness}
Due to the monotonicity of Horn constraints, we can show
that the solution synthesized for a given query and external
application composes with an internal solution to yield a
solution that satisfies both the query and non-query constraints.

\begin{theorem}[Soundness] \label{thm:soundness}
If $c$ is a query with $\wkvar_0(\yargs)$ in its body,
${\ksol \models \kconstrs}$, and $\wsol$ is the synthesized
solution for $\ksol(c)$ and $\wkvar_0(\yargs)$ then ${\ksol \cup \wsol \models \kconstrs \cup \{c\}}$.
\end{theorem}

The solution that \(\Hint\) produces for a \emph{single}
query $c$ generalizes to all other queries $\rconstrs$
by monotonicity.
That is, we can conjoin the different solutions \(\wsol\)
to yield a solution which satisfies all \(\rconstrs\)
(and thus \(\constrs\) by \autoref{thm:soundness}).
This shows that it is sound to solve
the external variables separately.

\paragraph{Maximality}
The assignment $\sol'$ is \emph{weaker than} $\sol$
written $\sol \leq \sol'$ if for every (internal or external)
variable $v \in \mathrm{dom}(\sol)$, we have ${\models \sol(v) \Rightarrow \sol'(v)}$.
The assignment $\sol'$ is \emph{strictly weaker than} $\sol$,
written $\sol < \sol'$, if $\sol \leq \sol'$ and $\sol \neq \sol'$.
A solution $\sol$ is \emph{a maximal} solution for $\constrs$
if there is no strictly weaker solution for $\constr$.
As the ordering is partial, there may be multiple maximal solutions.
Next, we show that when the external variable occurs only once in
a given (failing) query --- which holds 508/512 cases in our benchmarks ---
the synthesized solution is maximal for that query.

\begin{theorem}[Maximality] \label{thm:completeness}
If
$c$ is a query with $\wkvar_0(\yargs)$ in its body,
${\ksol \models \kconstrs}$,
$\wsol$ is the synthesized solution for $\ksol(c)$ and $\wkvar_0(\yargs)$,
and $\wkvar_0$ occurs once in $c$,
then
$\wsol$ is a weakest solution for $\ksol(c)$.
\end{theorem}

\paragraph{Monotonicity}
Next, we show why it is desirable
to use the \emph{strongest} (\ie least fixpoint)
solution for the internal variables,
as that produces the \emph{weakest}
\ie most permissive contract.

\begin{theorem}[Monotonicity]\label{thm:mono}
If ${\ksol \leq \ksol'}$ are internal solutions for \(\kconstrs\),
$c$ is a query with $\wkvar_0(\yargs)$ in its body, and
$\wsol$ (resp. $\wsol'$) is the synthesized solution for
$\ksol(c)$ (resp. $\ksol'(c)$) and $\wkvar_0(\yargs)$,
then
${\wsol' \leq \wsol}$.
\end{theorem}

\newcommand{\I}{\hspace{1em}}
\newcommand{\RQ}[1]{\textbf{RQ{#1}}}
\newcommand{\TLOC}{\textbf{LOC}\xspace}
\newcommand{\TFUN}{\textbf{Fns}\xspace}
\newcommand{\TREF}{\textbf{Ref}\xspace}
\newcommand{\HintAdd}{\textbf{Add}\xspace}
\newcommand{\HintRem}{\textbf{Rem}\xspace}
\newcommand{\HintSyn}{\textbf{Syn}\xspace}
\newcommand{\HintPct}{\textbf{Ann\%}\xspace}
\newcommand{\QEPct}{\textbf{No QE\%}\xspace}
\newcommand{\ChkS}{\textbf{Chk(s)}\xspace}
\newcommand{\SynS}{\textbf{Syn(s)}\xspace}
\newcommand{\Iters}{\textbf{Iters}\xspace}

\newcommand{\WSynS}{\textbf{WSyn(s)}\xspace}
\newcommand{\HSynS}{\textbf{HSyn(s)}\xspace}
\newcommand{\HAvgS}{\textbf{HAvg(s)}\xspace}
\newcommand{\HTO}{\textbf{HTimeout}\xspace}
\newcommand{\CHCs}{\textbf{CHCs}\xspace}
\newcommand{\HCHCs}{\textbf{H Solved}\xspace}
\newcommand{\WCHCs}{\textbf{W Solved}\xspace}
\newcommand{\Solved}{\textbf{Solved}\xspace}
\newcommand{\SolvedOnly}{\textbf{Uniq.}\xspace}
\newcommand{\Time}{\textbf{Time}\xspace}
\newcommand{\TOs}{\textbf{TOs}\xspace}

\section{Evaluation}\label{sec:eval}

We have implemented \tool on top of the \tflux
refinement type checker \cite{flux}.
In this section, we evaluate how much \tool
would \emph{reduce the effort} needed by a programmer
to verify a Rust crate.
To this end, we
(1)~curated four types of benchmarks that had been
\emph{previously} annotated with modular contracts
needed to verify different properties of interest,
(2)~"erased" the original "ground truth" contracts except those that
define the \emph{verification goal}, and then
(3)~simulated how \tool could be used to verify the
crate automatically, using access to the ground truth
as a proxy measure for the amount of assistance needed
from the developer.
Next, we detail our benchmarks and methodology,
and then discuss how we evaluate \tool by answering
the following research questions
\begin{itemize}[topsep=0.3\baselineskip, itemsep=0pt, parsep=0pt]
\item \RQ{1}: Does \tool synthesize \emph{useful} specifications? (\cref{sec:eval:useful})
\item \RQ{2}: Does \tool synthesize contracts \emph{efficiently}? (\cref{sec:eval:efficient})
\item \RQ{3}: Does \emph{modularity} affect synthesis? (\cref{sec:eval:modularity})
\item \RQ{4}: Does \tool benefit from \emph{polarization} and \emph{pruning}? (\cref{sec:eval:ablations})
\item \RQ{5}: Does \tool improve the state-of-the-art in \emph{symbolic} contract synthesis? (\cref{sec:eval:hornspec})
\item \RQ{6}: Does \tool improve the state-of-the-art in \emph{neural} contract synthesis? (\cref{sec:eval:neural})
\item \RQ{7}: When does \tool \emph{fail}? (\cref{sec:eval:fail})
\end{itemize}

\subsection{Benchmarks and Methodology}
We evaluate \tool on four Rust benchmarks,
which exercise different code features and verification goals.
We strip most refinements on user code,
keeping only those relevant to the verification goals
(\eg \inlineflux{Vec} index bounds).
We leave any refined signatures whose bodies cannot be checked by \tflux;
\tool ignores them as suggestion candidates because
their suggestions cannot be verified.
\par\vspace{5pt}
{ %
  \setlength{\parindent}{0pt}
\textbf{1. \pldibench} Our first few benchmarks are
vector bounds checking problems from the literature.
These comprise
\inlineflux{DotProduct}, \inlineflux{KMP},
\inlineflux{HeapSort}, \inlineflux{KMeans}, \inlineflux{Simplex},
and \inlineflux{FFT} drawn from the evaluation in \cite{flux}.
For this benchmark, the verification goal is safe vector
indexing.
We exclude any trivial benchmarks that \tflux could
verify without need for additional modular contracts.

\textbf{2. \neural} Neural is the full version of
\autoref{fig:mini-neural-flux}:
a simple, multi-level neural network using nested vectors,
including both forward and backward propagation across layers.
There are two verification goals.
First, vector bounds, as before.
Second, shape invariants
on the neural network and layer structs
which specify that the dimensions of the
different layers compose correctly.

\textbf{3. \vecdeque} VecDeque is a part of
the Rust standard library that implements
an API for a double-ended queue (deque)
implemented using Vectors.
The verification goal is proving
representation invariants on the
structure.
These invariants ensure that various
programmer-specified memory-safety related assertions
will not fail at runtime,
which \tflux also checks~\citep{aws-vecdeque}.

\textbf{4. \wave} WaVe is our largest benchmark, a previously
verified WebAssembly sandbox runtime \cite{wave}
which was ported to \tflux as part of its evaluation
\cite{flux}.
The verification goal is to ensure that
the runtime correctly implements a given security
policy, specified as contracts on the
API used to execute system calls for the
sandboxed code.
Thus, we evaluate \tool on \wave by erasing all the
refinements except those on the syscall API which
specify the verification goal.

}

\paragraph{Methodology: Simulating Programmer Guidance}
To simulate a programmer using \tool,
we ran \tool on each crate,
automatically accepting all synthesized
contracts, and \emph{repeating} the process
until either \tool had no further suggestions
or no refinement type errors remained.
Since \tool is incomplete, most of the time it would
run out of suggestions before it could fully verify the crate.
Thus, we simulated programmer intervention
by mechanizing two ways to provide
hints to get \tool unstuck:
by \emph{revealing} one of the original (ground truth)
refinements, or
by \emph{removing} an incorrectly synthesized
refinements.
Our evaluation reveals or removes as much as necessary
to allow \tool to verify the functions it was stuck on,
but no more.

\begin{table}[t!]
\begin{tabularx}{\linewidth}{lrrrrrrrrrr}
\toprule
\textbf{Crate}           & \TLOC & \TFUN & \TREF & \HintSyn & \HintAdd & \HintRem &  \HintPct   &  \ChkS  & \SynS & \Iters \\
\midrule
\inlineflux{DotProduct}  &   20  &     1 &       1 &        1 &        0 &        0 &     100\% &   0.18 & 0.05 &  2 \\
\inlineflux{KMP}         &   68  &     2 &       6 &        1 &        0 &        0 &     100\% &   0.27 & 0.03 &  2 \\
\inlineflux{HeapSort}    &   72  &     3 &       8 &        5 &        3 &        0 &      62\% &   0.49 & 0.35 &  5 \\
\inlineflux{KMeans}      &  167  &     8 &      26 &       16 &        7 &        0 &      70\% &   1.18 & 0.68 & 10 \\
\inlineflux{Simplex}     &  187  &     8 &      39 &       24 &        3 &        0 &      89\% &   0.68 & 1.28 &  4 \\
\inlineflux{FFT}         &  223  &     7 &      19 &       30 &        8 &        0 &      79\% &   2.16 & 1.79 & 12 \\
\neural                  &  652  &    14 &      37 &       24 &        2 &        2 &      92\% &   1.76 & 1.36 &  9 \\
\vecdeque                &  710  &    26 &      31 &       21 &        3 &        0 &      88\% &   0.78 & 0.47 &  5 \\
\wave                    & 7209  &   113 &     303 &      120 &       17 &        6 &      87\% &  24.00 & 2.38 &  9 \\
\midrule
\textbf{Total}           & 9308  &   182 &     469 &      242 &       43 &        8 &      84\% &  31.50 & 8.39 & 58  \\
\bottomrule
\end{tabularx}
\caption{Summary results running \tool on all benchmarks.
The \HintSyn column counts the total number of synthesized refinements,
counted atomically after syntactic de-duplication.
\HintAdd is the number of refinements (that \tool missed) that
had to be \emph{added} from the ground truth.
\HintRem is the number of (incorrect) refinements that had to
be removed from those synthesized by \tool.
\HintPct is the percentage of ground truth refinements
synthesized by \tool.
\Iters is the number of iterations that \tool took to verify
the benchmark.
\ChkS reports the total amount of time, in seconds,
across all iterations, spent doing refinement type checking.
\SynS is the time, across all iterations, spent on synthesizing
refinement contracts.
}
\label{fig:eval:summary}
\vspace{-2em} %
\end{table}

\subsection{Does \tool synthesize useful contracts?}\label{sec:eval:useful}

\Cref{fig:eval:summary} summarizes the results of our experiment
to measure whether \tool produces useful contracts.
The \HintSyn column counts the total number of synthesized refinements,
counted atomically after syntactic de-duplication.
\HintAdd is the number of refinements that
had to be \emph{added} from the ground truth, \ie
those which \tool failed to synthesize.
\HintRem is the number of (incorrect) refinements that had to
be removed from those synthesized by \tool.
\HintPct is the percentage of ground truth refinements
synthesized by \tool.
Our results show that in each benchmark
\tool was able to infer at least around
60\% of the refinements necessary for verification,
and in the larger benchmarks \neural, \vecdeque, and \wave it was
well over 75\%.
Indeed, over our entire benchmark suite, \tool synthesized
\synthpct{} of the needed contracts, which previously had to be handwritten.

\paragraph{Comparing Human and \tool Contracts}
Another aspect of usefulness is inferring \emph{reasonable}
contracts.
We examined the contracts \tool inferred in order to verify
all of the benchmarks.
These contracts were overall similar to the original handwritten
contracts; many were identical.
However, unlike humans, \tool is goal-directed and synthesizes
contracts that capture the minimum necessary for verification.
This presented as possibly odd but still safe signatures
such as the one for \dotprod, where the length of one vector
is greater than or equal to the length of the other.
This signature is still safe per \dotprod's implementation,
yet a human would just write that the lengths are equal.
Another interesting example is for a function in the \inlineflux{KMP} benchmark
which exits early if an input is malformed.
The human-authored specs ensure well-formed inputs,
but since \tool is error-directed, its specs lack this check.
As our goal was to ensure safety, we did not count this against \tool,
but a stricter contract would be necessary in order to ensure functional correctness.
While we allow odd contracts,
we count as failures \tool producing maximal and non-vacuous solutions
that are nevertheless undesirable; see \autoref{sec:eval:fail} for
a discussion and example.

Thus, overall, our evaluation suggests that even if a programmer
were to blindly accept every suggestion \tool makes,
they would just need to provide a bit of human
intuition to close the gap between a contract-less and
verified project.

\subsection{Does \tool synthesize contracts \emph{efficiently}?}\label{sec:eval:efficient}

We intend \tool to be used in an interactive fashion, as part of development,
and hence, it is important that it be fast.
The last three columns in \cref{fig:eval:summary} summarize our
evaluation of whether \tool can synthesize contracts efficiently.
Recall that \tool is goal directed: we start with
the base specifications for the verification goal, and then iteratively
accept the synthesized hints or add/remove refinements from the ground
truth, until the code is fully verified.
\Iters is the number of iterations that \tool took to verify
the benchmark.
\ChkS reports the total amount of time, in seconds,
across all iterations, spent doing refinement type checking.
This is the amount of time a user would have to wait
if they used \tflux alone without any contract synthesis.
\SynS is the time, across all iterations, spent on synthesizing
refinement contracts.
The total time spent by \tool is the sum of the two columns.
(These running times are on a desktop computer running Ubuntu
with a 6-core 3.6 GHz CPU and 16GB of RAM.)

Our results show that \tool adds little, and certainly very acceptable,
overhead on top of using \tflux; the time taken to synthesize
hints typically being less than the already short time to check the code.
In the worst case, \tool takes 0.6s longer to synthesize contracts
for \inlineflux{Simplex}, which had some large constraints with many
external Horn variables.
There is some room to optimize \tool further, such as by reducing
unnecessary SMT queries and doing some constraint simplification
ahead of making the QE query.
But even without these optimizations, we found \tool is efficient
enough to even use-on-save while editing code.
Empirically, \tool manages to scale at least as well
as \tflux in larger codebases such as \wave, where it
ran in 2.38s compared to the 24s taken by \tflux.

\subsection{Does \emph{modularity} improve synthesis?} \label{sec:eval:modularity}

\tool aims to synthesize contracts in a \emph{modular} fashion,
\eg synthesizing preconditions (\ie input refinements) purely
from how the inputs are used in the body of a given function,
or postconditions (\ie output refinements) just from how the
returned values are used at call-sites.
An alternative approach is \emph{whole-program} synthesis
\cite{houdini, lahiri09}, as done, \eg by \lh~\cite{vazou14},
which generates a single monolithic constraint for an entire program
or rather, entire Haskell module, using \emph{internal} Horn
variables to represent the unknown contracts for all
\emph{private} functions, but still requiring
manually provided contracts for every \emph{public}
function (or defaulting to the trivial unrefined
contract when none is provided.)
Thus, we also empirically compared \tool's \emph{modular},
goal-directed approach to the above \emph{whole-program}
analysis, that uses internal Horn variables for the unknown
contracts, and generates a single monolithic constraint
for each Rust module.

\paragraph{Even whole-program verifiers need \tool}
First, we observe that the problem \tool solves is complementary
to that of whole-program verifiers.
As all of the benchmarks require some non-trivial
refinements on public functions (exported by the module),
to no surprise, the whole-module approach could not
validate \emph{any} of the benchmarks.
But this is not the whole story, as private functions
may also be ``exposed'' to external refinements transitively,
which means in some cases the whole-program approach fails
to find non-trivial refinements for internal and external
variables alike.
As the only difference between
whole-program and modular constraints is size,
this suggests that \tool would still be useful if integrated
into whole-program verifiers such as \lh.

\paragraph{Efficiency}
Second, we observe that the whole-program analysis was
very \emph{inefficient}, as solving larger
monolithic constraints does not scale as nicely as
\tool's modular approach of solving many smaller
per-function constraints.
Though whole-program checking is fast on smaller benchmarks (under a
second), a single iteration took more than 8 minutes on \wave, which is nearly
an order of magnitude longer than \emph{all} 9 iterations of
checking-and-synthesis done by \tool to verify \wave.

\subsection{Do polarization and pruning improve specifications?} \label{sec:eval:ablations}
Next, we evaluate whether \emph{polarization} and \emph{pruning} improve \tool's contract synthesis.
\paragraph{Polarization}
In \cref{sec:overview:polarization}
we highlight the polarity differences between internal (\(\kvar\))
and external (\(\wkvar\)) variables.
Our approach exploits this difference by separately computing
the least fixpoint over the internal variables,
optimistically assuming each external variable as \(\ttrue\).
This raises two questions:
\begin{enumerate*}
  \item do we need to solve the internal variables \emph{at all}?, and
  \item is this optimistic solution \emph{sufficient}?
\end{enumerate*}

Across our benchmarks, 142 constraints needing contracts
(28\% of all) contain internal variables in their body.
For each such constraint, we instantiated the external variables
with their \emph{ideal}, \ie ground-truth, solution.
We then checked whether the constraint was valid under two
different solutions for the internal variables.
With a trivial internal solution,
\ie setting each \(\kvar\) to \(\ttrue\),
only 76 constraints (54\%) verify.
With an optimistic fixpoint solution,
127 constraints (89\%) verify.

These results show that, in nearly half the cases,
the external variables \emph{alone} are not enough to solve the constraint.
At the same time, only 11\% of constraints require a solution
\emph{stronger} than the one we can find optimistically.
We discuss the distribution and shape of the few cases
where solving external and internal variables jointly
is necessary in \autoref{sec:eval:fail}.

\paragraph{Pruning}
The \PruneVacuous procedure plays an important
role in ensuring the user is not overwhelmed
with spurious suggestions.
It turns out that SMT solvers too, can get
overwhelmed by spurious suggestions.
We evaluated a version of \tool \emph{without}
pruning and found that without it, the synthesized
contracts rapidly blow up, which then make downstream
\QuantElim calls and refinement type checking take longer and longer.
We were unable to complete the evaluation on \wave
after several minutes, because (absent pruning) \tool
kept generating larger and larger contracts with spurious
disjuncts that choked the \QuantElim queries.

\subsection{Does \tool improve the state of the art in symbolic synthesis?}
\label{sec:eval:hornspec}

\begin{table}[tp]
\begin{tabularx}{\linewidth}{X r r r r r r r r r r r}
  &
  & \multicolumn{4}{c}{\tool}
  & \multicolumn{4}{c}{\hornspec} \\
\cmidrule(lr){3-6} \cmidrule(lr){7-10}
  \textbf{Crate} & \CHCs & \Solved & \SolvedOnly & \Time (s) & \TOs
    & \Solved & \SolvedOnly & \Time (s) & \TOs \\
\midrule
\inlineflux{DotProduct} & 1 & 1     &  0 & 0.06 & 0 &   1 &  0 & 0.24   & 0 \\
\inlineflux{KMP}        & 1 & 1     &  1 & 0.17 & 0 &   0 &  0 & 2.47   & 0 \\
\inlineflux{HeapSort}   & 29 & 7    &  3 & 0.80 & 0 &   4 &  0 & 16.40  & 11 \\
\inlineflux{KMeans}     & 28 & 16   & 14 & 2.03 & 0 &   4 &  2 & 34.59  & 2 \\
\inlineflux{Simplex}    & 83 & 36   & 16 & 2.03 & 0 &  20 &  0 & 19.80  & 62 \\
\inlineflux{FFT}        & 78 & 43   & 28 & 3.41 & 0 &  29 & 14 & 51.19  & 37 \\
\neural                 & 54 & 39   & 20 & 2.94 & 0 &  21 &  2 & 38.65  & 10 \\
\vecdeque               & 36 & 25   &  8 & 1.32 & 0 &  18 &  1 & 17.56  & 11 \\
\wave                   & 201 & 169 & 61 & 7.71 & 0 & 110 &  2 & 116.64 & 55 \\
\midrule
\textbf{Total}          & 511 & 337 & 151 & 20.48 & 0 & 207 & 21 & 297.55 & 188 \\
\bottomrule
\end{tabularx}
\caption{Comparison of \tool and \hornspec.
\CHCs is the aggregate number of CHCs across each
CHC system \tool and \hornspec were run on.
\Solved is the number of CHCs solved by each.
\SolvedOnly is the number of CHCs uniquely solved by each tool.
\Time is the aggregate amount of time spent on each crate
(for \tool, this also includes
the time \tflux spent solving internal vars).
\TOs is the number of CHCs unverified due to timeouts
(5s per invocation) on each crate.
}
\label{fig:eval:hornspec}
\vspace{-2em} %
\end{table}

\hornspec is the state-of-the art CHC solver
explicitly designed to synthesize specifications modularly, \ie maximally~\citep{hornspec}.
We ran \hornspec on each CHC from
our benchmark.
We compare \hornspec to \tool in both
its \emph{ability} to solve CHCs
and the \emph{quality} of its solutions.

\paragraph{Efficacy.}
We compare \hornspec and \tool's abilities to
\emph{find} solutions in \Cref{fig:eval:hornspec}.
Since we were not evaluating quality,
we disabled maximality of solutions
to ensure \hornspec ran fast.
Over all CHCs, we compare
(\Solved)~how many CHCs each tool could solve,
(\SolvedOnly)~the number of CHCs solved uniquely by each tool,
(\Time)~how long it took each tool to run on each crate,
and (\TOs)~how many individual CHCs timed out for each tool (with a 5s timeout per invocation).
Unlike \tool, \hornspec solves \emph{systems}
of CHCs, so it either solves all constraints
generated for a function or none; \TOs counts
the number of individual CHCs left unsolved
from all timeouts.
Our comparison shows \tool is considerably more effective: it takes
more than an order of magnitude \emph{less} time
to solve nearly $60\%$ \emph{more} constraints.
Additionally, only 21 constraints are solved only by \hornspec
($10\%$ of all the constraints it solves).

\paragraph{Quality.}
To compare quality,
we enabled maximality on \hornspec
and ran it with a longer (10s) timeout.
It solved 70 CHC systems comprising 128 CHCs.
We observed two issues among the solutions.
First, lacking pruning (\autoref{sec:algo:external}),
all but 9 of \hornspec's solutions were full of
spurious disjuncts (e.g., $\mathit{vec.len < 0}$).
Of these, 8 were incomprehensibly large
(\(\sim\)500-1000 AST nodes) and
17 were contextually vacuous (\ie, wrong).
Second, lacking polarization, \hornspec
treats external and internal variables
alike, and twice did not generate
maximal solutions compared to \tool
(\autoref{sec:overview:polarization}).
In all, \hornspec
only found two better solutions than \tool
(both because \tool found \emph{none}).

\subsection{Does \tool improve the state of the art in neural synthesis?}
\label{sec:eval:neural}

\newcommand{\LMOnly}{LM Only\xspace}
\newcommand{\LMWick}{LM + Wick\xspace}
\newcommand{\Verified}{\textbf{Verified}\xspace}
\newcommand{\AvgTime}{\textbf{Time}\xspace}
\newcommand{\Cost}{\textbf{Cost}\xspace}
\newcommand{\LMTime}{\textbf{LM}\xspace}
\newcommand{\WickTime}{\textbf{\tflux (+ \tool)}\xspace}

\begin{table}[tp]\centering
\caption{WaVe Verification: \LMOnly{} \ensuremath{\rightarrow} \LMWick{}}
\small
\setlength{\tabcolsep}{3pt}
\begin{tabularx}{\linewidth}{@{}X *{5}{r@{\,\ensuremath{\rightarrow}\,}l}@{}}
  \textbf{Model}
  & \multicolumn{2}{c}{\Verified} & \multicolumn{2}{c}{\AvgTime}
  & \multicolumn{2}{c}{\Cost} & \multicolumn{2}{c}{\LMTime}
  & \multicolumn{2}{c}{\WickTime} \\
\midrule
  Luna & 0/5 & \textbf{3/5} & 561s & \textbf{388s} & \$0.16 & \textbf{\$0.05} & 395s & \textbf{167s}  & \ \textbf{167s} & 221s \\
  Terra & 2/5 & \textbf{4/5} & 511s & \textbf{368s} & \$1.46 & \textbf{\$0.42} & 365s & \textbf{170s} & \ \textbf{146s} & 198s \\
  Sol & 5/5 & 5/5 & 270s & \textbf{235s} & \$0.67 & \textbf{\$0.33} & 207s & \textbf{120s}            & \ \textbf{63s} & 115s \\
\bottomrule
\end{tabularx}
\medskip
\parbox{\linewidth}{\footnotesize
  Effect of \tool on LM-driven verification of \wave.
  We compare three OpenAI models (GPT-5.6 Luna, Terra, and Sol);
  each cell shows a model's result alone \ensuremath{\rightarrow}
  with \tool.
  We ran 5 trials per model and configuration,
  each with a timeout of 600 seconds, and report
  the number of trials that verified successfully~(\Verified),
  the average time per trial~(\AvgTime),
  the average cost per trial~(\Cost),
  the average time per trial on inference~(\LMTime),
  and the average time per trial running \WickTime.
}
\label{tab:wave-lm-wick}
\end{table}

Language Models (LMs) have proven effective for
specification synthesis \citep{sakkas25}.
We evaluate three frontier models from OpenAI's GPT 5.6 family
(Luna, Terra, and Sol, from least to most capable) on our benchmarks.
The models were generally able to verify our small benchmarks in one shot.
We conjecture this is because these benchmarks are
\begin{enumerate*}
  \item \emph{well-represented} in training data (\ie, are well-known
  algorithms and data structures), and
  \item \emph{small enough} to fit into context.
\end{enumerate*}
\wave meets neither criterion, which made it harder (and
in some cases impossible) for the models to verify.

\cref{tab:wave-lm-wick} shows how LMs perform on \wave with and
without a harness that allows them to apply \tool's suggestions.
We ran 5 trials per model with a timeout of 600 seconds
and tracked, on average,
how many trials resulted in a successful verification~(\Verified),
how long the trial took~(\Time),
how much the trial cost~(\Cost),
total inference time~(\LMTime),
and how long \tflux (and \tool) spent running (\WickTime).
\tool showed the most benefit to the weaker models (Luna and Terra).
Most notably, it increased successes from 0 to 3 (Luna) and from 2 to 4 (Terra).
It also reduced average runtime by \(\sim\)150s (\(\sim\)30\%),
and cost by \$0.11 (68\%) for Luna and \$1.04 (71\%) for Terra.
But even the strongest of the three, Sol, saw a reduction of
35s (13\%) in time and \$0.34 (50\%) in cost.
Even in runs where not much time was saved compared to LMs alone,
the time spent on inference (\LMTime) was cut in half
for all models by cooperating with the faster, deterministic \tool.

\begin{figure}
\begin{minipage}[b][][b]{0.50\linewidth}
\begin{fluxsh}
fn arg_min(x:{&Vec<f32>[@`$\xlen$`] | `$\wkvar_0(\xlen)$`})
  -> usize{`$v$`: `$v < \xlen$`} {
    let mut v, i, min = 0, 0, f32::MAX;
    while i < x.len() {
        if x[i] < min {
            v = i; min = x[i];
        }
        i += 1;
    }
    v
}
\end{fluxsh}
\end{minipage}%
\hfill
\begin{minipage}[b][][b]{0.49\linewidth}
\[
\begin{array}{l}
\forall {\xlen,i,v,b}.~{0 \le \xlen \wedge \wkvar_0(\xlen) \Rightarrow} \\
\I \kvar_1(0,~0) \\
\I \wedge {(0 \le i \wedge 0 \le v) \Rightarrow} \\
\I \I \kvar_1(i,~v) \Rightarrow \\
\I \I \I \neg (i < \xlen) \Rightarrow v < \xlen \\
\I \I \I \wedge i < \xlen \Rightarrow \\
\I \I \I \I \neg b \Rightarrow \kvar_1(i+1, v) \\
\I \I \I \I \wedge b \Rightarrow \kvar_1(i+1, i) \\
\end{array}
\]
\vspace{47pt}
\end{minipage}
\caption{
  A program computing the arg-min of a \inlineflux{Vec} \(x\)
  whose contract requires its output be a valid index (left)
  alongside its simplified VC (right).
  This illustrates a failure mode of \tool: the correct hint is
  \(\wkvar_0(\xlen) \doteq \xlen > 0\), but \tool cannot
  find it.
  This is because \(\xlen > 0\) does not directly imply the VC,
  but instead strengthens the loop invariant \(\kvar_1\).
  Since \tool does not attempt to solve internal inference variables,
  it can make no hint.
}
\label{fig:arg-min}
\vspace{-1.5em} %
\end{figure}

\subsection{When does \tool \emph{fail}?} \label{sec:eval:fail}

\newcommand{\ErrColCategory}{\textbf{Category}}
\newcommand{\ErrColCount}{\textbf{Count}}
\newcommand{\ErrColPct}{\textbf{\%}}
\newcommand{\ErrColGroup}{\textbf{Type}}
\newcommand{\ErrColGroupPct}{\textbf{Type \%}}

\newcommand{\ErrWkvarKvar}{\textsf{$\wkvar$-$\kvar$ Dep.}}
\newcommand{\ErrMultiAbduct}{\textsf{Multi-$\wkvar$}}
\newcommand{\ErrTheoryIssue}{\textsf{SmtTheory}}
\newcommand{\ErrBadReft}{\textsf{Wrong-$\wkvar$}}
\newcommand{\ErrBug}{\textsf{Crash}}

\newcommand{\ErrGroupTheory}{Incompleteness\xspace}
\newcommand{\ErrGroupImpl}{Implementation\xspace}

Of course, as it must be, owing to loops,
\tool is \emph{incomplete}, and hence, can
fail to synthesize the correct refinements.
Each of these failures in our benchmarks necessitates
an instance of \HintAdd where a missing ground truth
refinement is revealed to \tool, or of \HintRem where
an incorrect refinement is removed.
The errors fall into the following categories.

\begin{itemize}

\item \ErrWkvarKvar~(15;29\%) occurs when we need to strengthen an external
variable \(\wkvar\) in order to solve an internal variable
\(\kvar\) to prove a head, \ie \(\wkvar\) on its own is insufficient.
This is a form of incompleteness arising
from us solving the two sets of variables
\emph{separately}.

\item \ErrMultiAbduct~(7;14\%) occurs when we fail to find a solution
because the necessary solution uses \emph{at least two} \(\wkvar\)s.
This is incompleteness arising from us solving external
variables \emph{individually}.

\item \ErrTheoryIssue~(14;27\%) occurs when \(\QuantElim\)
fails because the SMT solver does not support
elimination for some theory.
In our case the theories causing these failures
are simple uses of uninterpreted functions
(\eg used in \wave to track if a flag is set),
so they could be addressed by implementing
a well-known approach such as the Ackermann
reduction \cite{Kroening16}.

\item \ErrBadReft~(11;22\%) occurs when we pick the wrong $\wkvar$
to solve, yielding refinements that, while technically safe,
are undesirable.

\item \ErrBug~(4;8\%)~are a handful of cases where \tflux
crashed or didn't accept \tool's synthesized refinement
(even though we verified it matched the ground truth).
\end{itemize}

Next, we provide small examples that illustrate the salient
categories from the above.

\paragraph{\ErrWkvarKvar: Mutually Dependent External and Internal Variables}
To make solving tractable, we solve
external (\(\wkvar\)) and internal (\(\kvar\)) variables
\emph{separately} --- our procedure
is thus incomplete when the solution of an internal variable
depends on the solution of an external variable; \eg
when a \emph{loop invariant} needs a
\emph{function precondition}.
\autoref{fig:arg-min} gives such an example with a function that
computes the arg-min of a \inlineflux{Vec} \inlineflux{x}, where we want
to verify that the output is in bounds of \inlineflux{x}.

The right of \autoref{fig:arg-min} shows the simplified Horn constraint
generated for \inlineflux{arg_min}, with the \emph{external}
variable $\wkvar_0$ for the input refinement (precondition)
on \inlineflux{x}, and the \emph{internal} variable $\kvar_1$
for the loop invariant on \inlineflux{i}.
Because \tool uses \Fixpoint to \emph{first} solve
the internal variable,
assuming the external variable is
$\ttrue$, it solves it to $\kvar_1(i, v) \doteq v \le \xlen$.
The reason why the loop invariant \emph{cannot} be stronger
is that the VC stipulates that \(\kvar_1(0, 0)\) must hold
(corresponding to the initial values of \inlineflux{i} and
\inlineflux{v}) and we do not know that \(0 < \xlen\).
However, this invariant is too weak to let us prove that
upon exit, \(v < \xlen\).
Instead, \emph{if} we had solved the \emph{external} variable
\(\wkvar_0(\xlen)\) as $\wkvar_0(\xlen) \doteq \xlen > 0$,
then that would have yielded a stronger solution for the internal
variable --- namely $v < \xlen$ --- which would have sufficed to
prove the goal.
Examples like this suggest an improvement to \(\Fixpoint\) which
tracks what strengthenings of internal variables \(\kvar\) may be
possible with an external variable,
but these would be heuristic,
as with the solutions to any undecidable problem.

\paragraph{\ErrMultiAbduct: Multiple External Variables}
To be efficient, \tool focuses on synthesizing
refinements for \emph{individual} external Horn
variables $\wkvar$ to eliminate an error.
Thus, \tool will fail if the refinement is only expressible
across \emph{multiple} external variables.
Consider the code below, simplified from \inlineflux{FFT}.
\begin{minipage}{0.6\linewidth}
\begin{fluxsh}
fn chained_eqs(x: Vec<f32>[@`$\xlen$`]) -> Vec<f32>[`$\xlen$`] {
    let y = f1(x);
    let z = f2(y);
    z
}
\end{fluxsh}
\end{minipage}
\hspace{0.05\linewidth}
\begin{minipage}{0.35\linewidth}
\[
\begin{array}{l}
\forall {\xlen,\ylen,\zlen}.~{0 \le \xlen \Rightarrow} \\
\I {0 \le \ylen \wedge \wkvar_1(\xlen, ~\ylen)\Rightarrow} \\
\I \I {0 \le \zlen \wedge \wkvar_2(\ylen,~\zlen)\Rightarrow} \\
\I \I \I (\xlen = \zlen)
\end{array}
\]
\end{minipage}

\noindent
\tool uses the below \emph{templates} for \inlineflux{f1} and \inlineflux{f2}
to generate the constraint for \inlineflux{chained_eqs} above.
\begin{fluxsh}
fn f1(Vec<f32>[@`$\xlen$`]) -> Vec<f32>{`$\ylen$`: `$\wkvar_1(\xlen,~\ylen)$`}
fn f2(Vec<f32>[@`$\ylen$`]) -> Vec<f32>{`$\zlen$`: `$\wkvar_2(\ylen,~\zlen)$`}
\end{fluxsh}
One obvious solution is to chain equalities, \ie
\[
    \wkvar_1(\len x, \len y) \ \doteq\ \len x = \len y \quad \quad
    \wkvar_2(\len y, \len z) \ \doteq\ \len y = \len z
\]
which by transitivity proves \(\xlen = \zlen\).
However, this requires solving for \(\wkvar_1\) and \(\wkvar_2\) simultaneously,
which while possible cannot be done with just a single QE step
\citep{multi-abduction}.
\tool is efficient because it solves each alone,
but it thus cannot find any (non-vacuous)
solutions, requiring human intervention.

\paragraph{\ErrBadReft: Undesirable Refinements}
Sometimes \tool reports a maximal, non-vacuous refinement
that is clearly unwanted.
Consider the following code and VC, adapted from \neural.
\begin{minipage}{0.58\linewidth}
\begin{fluxsh}
fn le(a:usize, b:usize) -> bool
fn le_assert(a:usize{`$\wkvar_0$`(a)}, b: usize) {
    if le(a, b) { assert(a <= b) }
}
\end{fluxsh}
\end{minipage}%
\begin{minipage}{0.39\linewidth}
\[
\begin{array}{l}
\\
\forall {a,b, v}.~{\wkvar_0(a) \wedge (a \ge 0) \wedge (b \ge 0) \Rightarrow} \\
\I {v \Rightarrow} a \le b
\end{array}
\]
\vspace{10pt}
\end{minipage}

If we ran \tool on this, it would happily report that you can
solve \(\wkvar_0(a) \doteq a < 1\).
While not vacuous, this \emph{is} contextually equivalent
to \(a = 0\).
We could verify \neural by propagating a near-vacuous refinement,
but we instead conservatively count it as an error (though it is technically not).
For future work, we imagine filtering
 ``effectively vacuous'' contracts, \ie those which admit only
a small number of inputs (in the case of the above example, just 1).

\newcommand{\tocite}[1]{{\color{red}[#1]}}
\section{Related Work}\label{sec:related}

Specification synthesis is a long-standing and long-studied challenge in automated verification.

\paragraph{Refinement Types Inference.}
Specification synthesis can be expressed as a refinement inference problem by allowing
refinements in function signatures to be inferred automatically.
\citet{LiquidTypes} introduced \emph{liquid types} as a general
framework for refinement type inference.
The framework relies on syntax-directed typing rules to generate a set
of constrained Horn clauses (CHCs) that are later solved via predicate
abstraction using the liquid fixpoint algorithm \citep{LiquidTypes,LocalRefinement}.
This approach is effective at inferring local inductive invariants, but it synthesizes
vacuous specifications for open functions that lack clients or whose bodies are unknown.
We take liquid fixpoint as a basis, which allows us to infer inductive invariants, and
extend it to synthesize non-vacuous specifications for open functions.
\citet{refinement-inference-horn-opt} presents a method to infer
\emph{maximally preferred} refinement specifications via reduction to
a Horn constraint optimization problem.
Their approach can synthesize limited higher-order specifications by inferring
refined function types.
However, to our knowledge it has not been combined with more
expressive language constructs like polymorphic data types; consequently
they cannot infer the kind of quantified invariants supported by \tool.

\paragraph{Abductive Inference.}
Logical abduction --- the inference of
missing hypotheses for a given premise and conclusion --- has
been used to infer inductive invariants~\citep{abductive-inductive-inv}
and preconditions~\citep{bi-abduction}.
\citet{multi-abduction} generalized the notion to \emph{multi-abduction}
to solve multiple abduction problems at once.
Their approach uses a \emph{counterexample-guided inductive synthesis} (CEGIS) loop to
iteratively strengthen specification until they are sufficient to
prove a provided postcondition.
Like our approach, theirs relies on quantifier elimination.
However, they cannot synthesize quantified specifications
which we achieve via type-level parametric reasoning.

\paragraph{CHC-based specification synthesis.}
The problem of solving CHCs has gained attention in recent years.
Many existing tools focus on the verification of closed
programs~\citep{chc-1,chc-2,chc-3,chc-4}
but infer vacuous specifications when programs are open
(the same problem faced by liquid fixpoint).
\citet{hornspec} presented an algorithm to synthesize maximal specifications
for open programs by solving a set of CHCs in a tool called \hornspec.
By combining forward and backward reasoning in an iterative algorithm,
their approach can also infer inductive invariants.
\hornspec is more sophisticated, but not well-suited to the CHCs of
\tflux programs.
It solves fewer CHCs in more time than \tool (\cref{sec:eval:hornspec}),
and its solutions aren't maximal in our desired metric (\cref{sec:overview:polarization}).
\citet{optimal-chc} proved that the maximization problem is undecidable,
and presented an algorithm \tname{optPCSat} based on CEGIS
which permits polarization of variables the same way \tool does.
While \tname{optPCSat} improves upon the \emph{maximality} of CHC solving,
in their evaluation it finds solutions for fewer problems
in more time than \hornspec, which \tool outperforms for our use case.
More recently, \citet{maximal-quantified-array} proposed a method to
synthesize quantified preconditions over the theory of arrays, but it
is limited to a restricted form of quantified formulas.

\paragraph{Data-driven approaches.}
Several works have explored synthesizing specifications and
invariants by learning relationships from data~\citep{data-1,data-2, data-3}.
In particular, \citet{elrond} study a setting similar to ours in which
functions are open, although their problem setting is the dual of ours:
deducing specifications from the \emph{use} of functions whose implementations
are unknown.
Data-driven approaches have the advantage of not being restricted by
SMT theories, although they require generating suitable training data.
It would be interesting to apply these approaches to \tool.

\paragraph{Neural inference.}
Recent interest in AI research has motivated work that uses neural models
to synthesize annotations for automated verifiers,
typically function specifications and inductive invariants
~\citep{laurel,autoverus,dafny-pro,dafny-annotator,towards-ai-for-dafny}.
Work by \citet{sakkas25} is particularly relevant to ours
as they use a neural model to infer refinement type specifications
for \lh~\citep{vazou14}.
While frontier models function more autonomously than \tool,
they are nondeterministic and an order of magnitude slower.
\autoref{sec:eval:hornspec} discusses how
\tool can complement neural inference in
cases too hard to one-shot.

\paragraph{Usability of formal methods.}
\tool is motivated by research which suggests users
struggle to find both \emph{where} and \emph{what}
they need to add to fix a failing proof.
\citet{usability-of-liquid-types} and \citet{dafny-usability}
identify several areas of improvement by studying users
of \lh and \tdafny respectively,
both verifiers which benefit from automation at the cost
of error comprehension.
Both studies highlight the difficulty of comprehending
the overall proof state,
which, compounded with unhelpful error messages,
results in programmers blindly adding assertions
in hopes of a fix.

\section*{Data Availability}
We have implemented our approach in \tool
as an extension to \tflux and will be
submitting it as an artifact.
Our benchmarks are publicly available:
\wave and all of the benchmarks in \pldibench
were taken from the benchmarks
for \cite{flux}.
\vecdeque is an adaptation
of \cite{aws-vecdeque} and the port of it to
\tflux is taken from
\href{https://github.com/flux-rs/examples}{https://github.com/flux-rs/examples}.
\neural is taken from
\href{https://github.com/flux-rs/flux-demo}{https://github.com/flux-rs/flux-demo}.

\bibliography{references}

\end{document}